\documentclass[twocolumn,numberedappendix]{ojap}
\submitted{}

\usepackage[T1]{fontenc}

\def\HII{{H\,{\textsc{ii}}}}
\def\n2o2{{N2O2}}%
\def\dd16{{N2S2 - N2H$\alpha$}}
\def\Ha{{H$\alpha$}}
\def\Hb{{H$\beta$}}

\usepackage{graphicx}
\usepackage{float}
\usepackage{amsmath}
\usepackage{amssymb}
\usepackage{newtxtext,newtxmath}
\usepackage[usenames, dvipsnames]{xcolor}
\usepackage{wasysym}
\usepackage{placeins}
\usepackage{comment}
\usepackage{orcidlink}
\usepackage{CJKutf8}
\hypersetup{hidelinks}
\newcommand{\cjkchar}[1]{\begin{CJK*}{UTF8}{gbsn}#1\end{CJK*}}
\DeclareUnicodeCharacter{9648}{\cjkchar{\Unicode{"96}{"48}}}
\DeclareUnicodeCharacter{5343}{\cjkchar{\Unicode{"53}{"43}}}
\DeclareUnicodeCharacter{60E0}{\cjkchar{\Unicode{"60}{"E0}}}
\DeclareUnicodeCharacter{2248}{\ensuremath{\approx}}
\makeatletter
\long\def\@makecaption#1#2{%
 \noindent\begin{minipage}{0.9999\linewidth}%
   \if\csname ftype@\@captype\endcsname 2
   \vspace*{\abovecaptionskip}\noindent\footnotesize #1. #2\par\medskip
   \else
   \vspace*{\abovecaptionskip}\noindent\footnotesize #1 #2\par\vskip \belowcaptionskip
   \fi
 \end{minipage}\par}
\def\fnum@table{Table~\thetable}
\makeatother
\providecommand{\dodoi}[1]{doi:~\href{http://doi.org/#1}{\nolinkurl{#1}}}
\providecommand{\doeprint}[1]{\href{http://ascl.net/#1}{\nolinkurl{http://ascl.net/#1}}}
\providecommand{\doarXiv}[1]{\href{https://arxiv.org/abs/#1}{\nolinkurl{https://arxiv.org/abs/#1}}}

\shorttitle{TYPHOON \HII\ regions}
\shortauthors{Grasha et al.}

\begin{document}
\title{HII Region Properties of the TYPHOON Spiral Galaxies}

\author{K. Grasha\orcidlink{0000-0002-3247-5321}\altaffilmark{1,2},
Q. H. Chen (陈千惠)\orcidlink{0000-0002-4382-1090}\altaffilmark{1},
L.J. Kewley\orcidlink{0000-0001-8152-3943}\altaffilmark{3},
A. J. Battisti\orcidlink{0000-0003-4569-2285}\altaffilmark{4,1},
R. L. Beaton\orcidlink{0000-0002-1691-8217}\altaffilmark{5},
B.F. Madore\orcidlink{0000-0002-1576-1676}\altaffilmark{6,7},
J.A. Rich\orcidlink{0000-0002-5807-5078}\altaffilmark{6},
M. Seibert\orcidlink{0000-0002-1143-5515}\altaffilmark{6}}
\altaffiltext{1}{Research School of Astronomy and Astrophysics, Australian National University, Weston Creek, ACT 2611, Australia}
\altaffiltext{2}{Visiting Fellow, Harvard-Smithsonian Center for Astrophysics, 60 Garden Street, Cambridge, MA 02138, USA}
\altaffiltext{3}{Center for Astrophysics $|$ Harvard \& Smithsonian, 60 Garden Street, Cambridge, MA 02138, USA}
\altaffiltext{4}{International Centre for Radio Astronomy Research, University of Western Australia, 7 Fairway, Crawley, WA 6009, Australia}
\altaffiltext{5}{Space Telescope Science Institute, 3700 San Martin Drive, Baltimore, MD 21218, USA}
\altaffiltext{6}{The Observatories, Carnegie Institution for Science, 813 Santa Barbara Street, Pasadena CA 91106, USA}
\altaffiltext{7}{Department of Astronomy and Astrophysics, University of Chicago, Chicago, IL, USA}
\email{kathryn.grasha@anu.edu.au}

\begin{abstract}
Where metals sit within a galaxy disk records how its gas has been mixed, accreted, and enriched, yet integral field spectroscopy of nearby galaxies usually covers only their inner regions. Using the TYPHOON survey, we present a public catalog of 2126 \HII\ regions across the entire star-forming disks of sixteen nearby spiral galaxies, beyond $R_{25}$ in most of them and out to $3\,R_{25}$, and measure their metallicities, ionization parameters, pressures, densities, extinctions, sizes, and H$\alpha$ luminosities. Their luminosity function matches other nearby spirals, but their sizes track the resolution, so many are likely blends. Radial metallicity gradients are negative or flat, with the three flattest in galaxies with evidence of past interactions, consistent with interaction-driven inflows. We also find that the local link between metallicity and ionization parameter, which earlier studies report with mixed signs, is largely an artifact of measuring both from the same [O\,\textsc{ii}] line: its sign follows which emission lines the metallicity calibrator shares with the ionization parameter, and it survives in only a few galaxies, so such relations must be tested against measurement noise. A radial gradient does not capture the full chemical structure of a disk: in a cross-validated test that assumes no spiral-arm geometry, the metallicity at a fixed radius varies coherently around the disk in half of the galaxies, whereas the ionization parameter rarely does. The ionization parameter responds only to the stars ionizing each region today, while the metallicity records past enrichment, so the gas may retain an imprint of where its metals were produced. Seeing this requires mapping entire disks, since a radial profile averages it away.
\end{abstract}

\keywords{galaxies: abundances --- galaxies: ISM --- galaxies: spiral --- \HII\ regions --- ISM: abundances --- ISM: evolution}

\maketitle

\section{Introduction}\label{sec:intro}

The gas-phase metallicity of a galaxy records the balance between enrichment by star formation and the inflow and outflow of gas \citep{ma16, torrey19, maiolino19}. It is usually expressed as the oxygen abundance, $12+\log({\rm O/H})$, and measured from the emission lines of \HII\ regions, which trace recent star formation through the ionizing photons of young, massive stars \citep{henry99, kewley19_araa}. Since \citet{aller42} first observed radially decreasing [O\,\textsc{iii}] line ratios in M33, negative radial metallicity gradients have been measured in nearly all massive disk galaxies \citep[e.g.,][]{searle71, shields74, vila-costas92, zaritsky94, sanchez12, sanchez14, sanchez-menguiano18, poetrodjojo21}. They are interpreted as a signature of inside-out disk formation \citep[e.g.,][]{boissier99, chiappini01, fu09, ho15, belfiore17, belfiore19} and used to constrain chemical evolution models \citep[e.g.,][]{tinsley80, edmunds95, prantzos00, kobayashi07, taylor16, bellardini21, sharda21}. The environment matters too: interacting galaxies have systematically flatter gradients than isolated ones \citep{kewley10, rupke10, rich12, rosa14}, which simulations attribute to interaction-driven inflows carrying metal-poor gas from the outer disk inwards \citep{torrey12}.

A radial gradient, however, describes only the azimuthally averaged abundance. It cannot tell us whether the gas at a given radius is well mixed, because any variation around the disk is averaged away. Spiral arms, bars, and the streaming motions associated with them are expected to imprint non-axisymmetric patterns on the abundance distribution: gas enriched by star formation in an arm is carried downstream, and whether an arm/interarm or lopsided pattern survives depends on how quickly metals are mixed around the disk compared with the time between successive arm passages \citep{roy95, grand16, baba16, krumholz18}. Azimuthal variations are therefore a direct probe of how efficiently the ISM mixes on kiloparsec scales. Some studies find no significant difference in metallicity between arm and interarm regions \citep{martin96, li13, kreckel16, zinchenko16, berg20}, while others find faint but distinct azimuthal variations \citep{sanchez-menguiano16, sanchez-menguiano17, ho17, ho18, kreckel19}. \citet{ho19} found azimuthal variations in electron temperature in NGC~1672, which suggests that such variations are not an artifact of strong-line calibrations \citep[e.g.,][]{kewley08, bresolin16, peimbert17}. Most of these studies cover a small number of galaxies, often with fields of view that include only part of each disk.

On the scale of individual \HII\ regions, a related question is whether a region's metallicity is linked to its ionization state. Photoionization and wind-driven bubble models predict that the ionization parameter should decrease with metallicity \citep{dopita86, dopita06}, but observations have found anticorrelations, no correlation, and positive correlations (e.g., \citealt{grasha22}; see the discussions in \citealt{ji22} and \citealt{garner25}). Resolved observations of individual giant \HII\ regions, in contrast, find strong internal variations in ionization but nearly uniform abundance-sensitive line ratios \citep[e.g., NGC~604;][]{garner26}, and the relation recovered from a sample of regions depends strongly on the models and emission lines used \citep{ji22}. Because the most widely used strong-line diagnostics of the metallicity and the ionization parameter often share emission lines, any test for a local coupling between the two must also account for the correlated uncertainties this introduces.

All of these measurements depend on how \HII\ regions are identified, which is the first question our catalog must address. The \HII\ region luminosity function, with slopes of $\alpha\sim1.5$--2, reflects the hierarchical, scale-free nature of star formation \citep{elmegreen96}, and comparing it between surveys tests whether a catalog recovers a realistic population \citep[e.g.,][]{whitmore14, santoro22}. Region sizes and the luminosity--size relation, in contrast, can depend strongly on the physical resolution of the data and on the cataloging method \citep{zurita26}. At coarser resolution, neighboring regions blend into larger complexes, and every property measured from their combined spectrum becomes a luminosity-weighted mean. The \HII\ region population therefore needs to be characterized before relations between regions are interpreted.

Integral field spectroscopy (IFS) provides complete spatial coverage without pre-selecting bright \HII\ regions from narrowband images, which biases long-slit and multi-object studies. Most IFS instruments, however, have fields of view \citep[e.g., MUSE;][]{bacon10} that cover only the inner parts of the nearest galaxies, where the ISM can be studied at the highest physical resolution. The TYPHOON/PrISM (Progressive Integral Step Method) Program instead maps the full optical disks of large nearby galaxies, with fields of view of $18'$ on a side, corresponding to roughly 20 to 110~kpc across at the distances of our galaxies. This makes it possible to study \HII\ regions around the full circumference of each disk. This is not the first TYPHOON study of \HII\ regions: \citet{grasha22} presented an initial data release of \HII\ region metallicities, ionization parameters, and pressures, and \citet{qchen23} measured metallicity gradients along and beyond the bars of barred galaxies. Here we analyze sixteen galaxies with a single, homogeneous catalog. At about 30--170~pc per spaxel, the median region in our catalog (diameter about 380~pc) spans only 4.4 spaxels across (about 15 spaxels in area), so TYPHOON does not resolve classical \HII\ regions, which are a few to tens of parsecs across, and mostly samples giant \HII\ regions of about 100--1000~pc \citep{kennicutt84}.

In this paper, we present a public catalog of 2126 \HII\ regions across the full star-forming disks of sixteen TYPHOON spiral galaxies, with their metallicities, ionization parameters, ISM pressures \citep{kewley19_apj}, electron densities, extinctions, sizes, and H$\alpha$ luminosities, measured with a single, homogeneous analysis. We use it to characterize the \HII\ region population, to measure the radial metallicity and ionization-parameter gradients, to test whether the gas at a given radius is mixed around the disk, and to test the local relation between metallicity and ionization parameter (see also \citealt{grasha22}). We find that the metallicity varies coherently around the disk in half of the galaxies, whereas most of the local correlation between metallicity and ionization parameter is produced by shared emission lines.

This paper is organized as follows. Section~\ref{sec:obs} describes the TYPHOON survey and our galaxies. Section~\ref{sec:analysis} describes how we identify the \HII\ regions, measure their emission lines, and characterize their population, and Section~\ref{sec:props} describes the physical conditions we derive from them. Section~\ref{sec:results} presents the radial gradients, the relation between the residual metallicity and the ionization parameter, and the azimuthal structure. We discuss these results in Section~\ref{sec:discussion} and summarize our conclusions in Section~\ref{sec:conclusion}.

\section{The TYPHOON Survey and Observations}\label{sec:obs}

\begin{figure*}
\includegraphics[width=\textwidth]{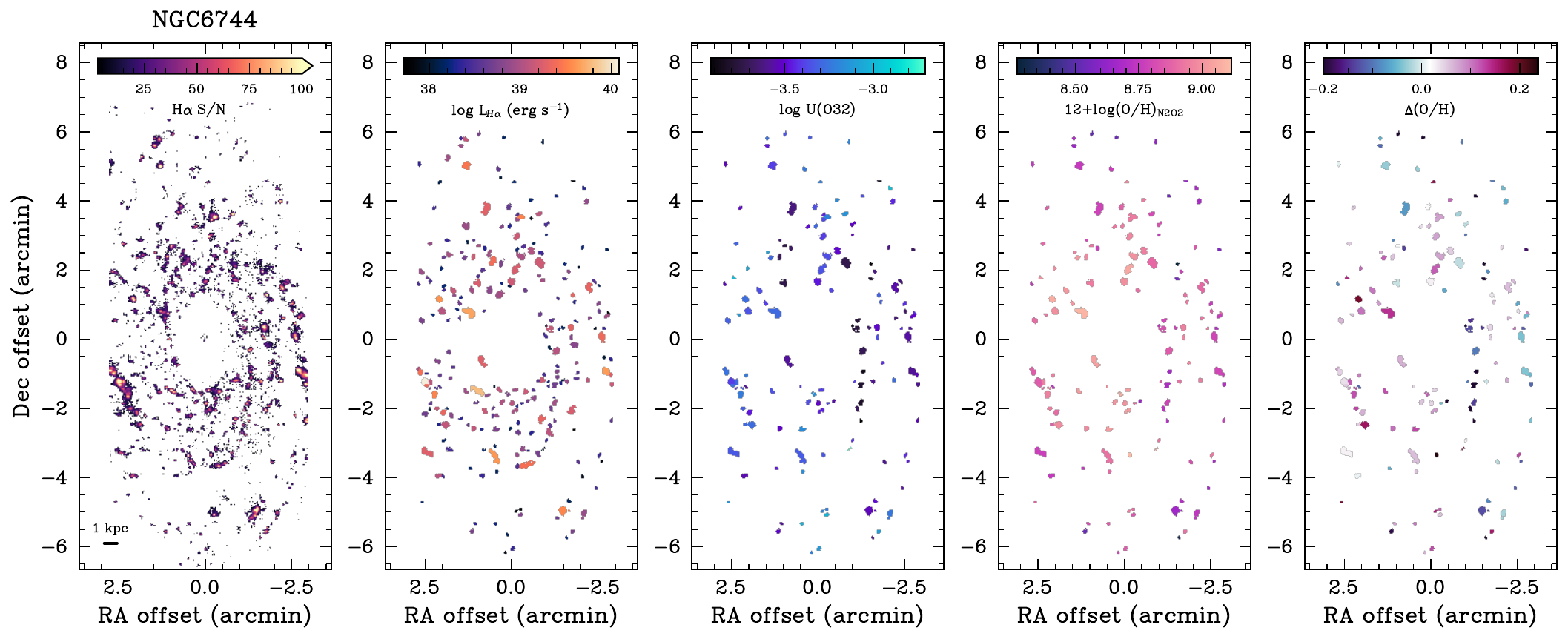}
\caption{H$\alpha$ signal-to-noise map for NGC~6744 (leftmost panel); spaxels with S/N less than 3 and emission-line ratios not consistent with star formation are not shown. The black bar in the lower left of this panel represents 1~kpc at the distance of NGC~6744. The remaining four panels show the \HII\ regions identified with \texttt{HIIphot} from the \texttt{LZIFU} H$\alpha$ map, color-coded (left to right) by: the H$\alpha$ luminosity of each region; the ionization parameter, $\log U$, from the O32 diagnostic; the absolute gas-phase oxygen abundance, 12+log(O/H), from the \n2o2\ diagnostic \citep{kewley02}; and the residual metallicity, $\Delta$(O/H), after removal of the galaxy's radial abundance gradient (Section~\ref{sec:delOH}).}
\label{fig:galaxies}
\end{figure*}

The TYPHOON Program (PI: B.F. Madore) is a panoramic IFS survey of nearby galaxies conducted using the (now decommissioned) Wide-Field CCD imaging spectrograph on the 2.5m du~Pont telescope, located at the Las~Campanas Observatory in Chile.  The survey provides contiguous coverage across the optical range (3650--8150~\AA) with a spectral resolution of $R\sim850$ at 7000~\AA, a full width at half maximum (FWHM) of about 8~\AA\ (about 6~\AA\ in the V band; instrumental dispersion $\sigma\approx3.5$~\AA). The spectra are resampled to a linear 1.5~\AA\ per pixel, chosen so that no information is lost from the blue grism's native dispersion. The detector pixel scale is $0.484''$ per pixel, and the spatial sampling is one spaxel of $1.65''$. The 16 galaxies analyzed here span stellar masses of $\log(M_\star/{\rm M}_\odot)\approx9.2$--10.9 and morphological types Sa--Sd, drawn from the TYPHOON main sample to provide wide coverage in mass, star-formation rate, and morphology across spiral galaxies. Prior TYPHOON-based analyses have used this same survey to examine bar-driven perturbations to radial metallicity gradients \citep{qchen23} and azimuthal (arm/interarm) variations in star-formation rate and metallicity \citep{chen24a}, and the relation between dust, gas, and metal abundance \citep{park24}; here we instead characterize the resolved \HII\ region population across the full sample and its radial and azimuthal abundance structure.

The TYPHOON data are constructed using a Progressive Integral Step Method (PrISM). Each slit position gives a long-slit spectrum, and stepping the slit across the galaxy builds a 3D data cube in which every spatial pixel (spaxel) has its own spectrum. Details about the TYPHOON Program will be presented in a forthcoming paper (M. Seibert et al., in preparation). Here we summarize the aspects relevant to this study. The slit has dimensions $18'\times1.65''$ and is moved perpendicular to its length after each 600~s exposure. A spaxel is $1.65''$ on a side, set by the slit width, and the slit is stepped by the same $1.65''$; the physical scales in Table~\ref{tab:1} are for one spaxel. Scanning continued until the entire optical disk was covered. The data come from observing runs between 2011 and 2018. Observations were taken only when the seeing was better than the slit width of 1.65$''$. Spectrophotometric standard stars were observed each night.

The data are reduced using standard long-slit data reduction techniques, as described in \citet{ho17}. The wavelength calibration has a typical root-mean-square value 0.05~\AA\ for the entire data set. Flux calibration is accurate to $\sim$2\% at the spaxel scale over the range of 4500--7500~\AA. The reduced long-slit 2D spectra from individual nights are tiled together and astrometrically aligned to \textit{Gaia} reference stars. These WCS-aligned data are then combined to form the final 3D data cube (M. Seibert et al., in preparation) with an astrometric accuracy of $\sim$1~spaxel. The instrumental dispersion is $\sigma\approx3.5$~\AA. We typically reach a 3$\sigma$ surface brightness sensitivity for H$\alpha$ of $4.2 \times 10^{-17}$~erg~s$^{-1}$~cm$^{-2}$~arcsec$^{-2}$. Because the metallicity, ionization parameter, and pressure are all inferred from line ratios, our results depend only on the relative flux calibration.

\begin{table*}
\caption{ Properties of the TYPHOON spiral galaxies. Columns list the:
(1) galaxy name;
(2) distance (Mpc), from \citet{anand21} where available, from \citet{sorce14} (colour-adjusted distance) for NGC 289 and NGC 1744, and from \citet{leroy19} for NGC 1313 and NGC 2442;
(3) $R_{25}$, the mean radius of the 25 mag arcsec$^{-2}$ isophote (B-band) from RC3 \citep{devaucouleurs91}, in kpc;
(4) log of the stellar masses M$_\star$ (M$_\odot$) from \citet{leroy19}, except for the value marked $\dagger$ for NGC 289 \citep{sheth10};
(5) log of the star formation rate (SFR) M$_{\odot}$/yr from \citet{leroy19}, except for the value marked $\dagger$ for NGC 289 \citep{grosbol08};
(6) galaxy inclination (degrees);
(7) position angle, measured from North to East on the V-band image;
(8) de Vaucouleurs morphology class \citep{devaucouleurs91};
(9) physical size of one $1.65''$ spaxel (parsec/spaxel); and
(10) total number of \HII\ regions (Section~\ref{sec:HIIphot}). }
\label{tab:1}
\begin{tabular*}{\textwidth}{@{\extracolsep{\fill}}lccccccccc}
\hline
Galaxy & Distance & RC3 Radius R$_{25}$ & log M$_\star$ & log SFR & Inclination & P.A. & RC3 type & Resolution & \HII\ Regions \\
 & (Mpc) & (kpc) & (M$_\odot$) & (M$_{\odot}$/yr) & (deg) & (deg) &  & (pc/spaxel) & \\
(1) & (2) & (3) & (4) & (5) & (6) & (7) & (8) & (9) & (10) \\
\hline
NGC 289 & 21.4		& 15.9	& 10.6$^{\dagger}$	& 0.17$^{\dagger}$	& 43.0 & 132.3	& SAB(rs)bc	& 171	& ~~60 \\
NGC 1313 & ~~4.2		& ~~5.6	& ~~9.26		& $-$0.17	& 40.5 & ~~34.0		& SB(s)d		& ~~34	& 163 \\
NGC 1365 & 19.6		& 32.0	& 10.75	& 1.15		& 35.7	& ~~49.5		& SB(s)b		& 157	& 154 \\
NGC 1512 & 18.8		& 24.4	& 10.57	& $-$0.12	& 51.0 & ~~40.0		& SB(r)a		& 150	& ~~22 \\
NGC 1566 & 17.7  	& 21.4	& 10.67 	& 0.65      & 49.1 & ~~44.2 	& SAB(s)bc	& 142	& 173 \\
NGC 1744 & 10.1		& 11.9	& ~~9.23		& $-$0.71	& 69.9	& $-$88.0& SB(s)d		& ~~81 	& ~~51 \\
NGC 2442 & 21.5		& 17.2	& 10.84		& 0.64		& 50.3 & ~~12.3 	& SAB(s)bc pec & 172	& ~~33 \\
NGC 2835 & 12.2 	& 11.7 	& ~~9.67  	& $-$0.10	& 56.2 & ~~91.3& SB(rs)c   	& ~~98 	& 123 \\
NGC 2997 & 14.1		& 18.3	& 10.46	& 0.45		& 40.0 & 110.0	& SA(s)c		& 113	& 203 \\
NGC 3521 & 13.2  	& ~~7.8 	& 10.83	& 0.42      & 60.0 & 107.0  	& SAB(rs)bc & 106 	& 127 \\
NGC 4536 & 16.3		& 18.0	& 10.19	& 0.47		& 73.1 & 106.7	& SAB(rs)bc	& 130	& ~~65 \\
NGC 5068 & ~~5.2	 	& ~~5.5 	& 9.36  	& $-$0.56	& 27.3 & 137.0  	& SAB(rs)cd & ~~42 	& 135 \\
NGC 5236 & ~~4.9	 	& ~~9.2 	& 10.41 	& 0.62      & 32.5 & ~~44.9   	& SAB(s)c   	& ~~39 	& 348 \\
NGC 5643 & 12.7		& ~~8.5 	& 10.06	& 0.33		& 29.6 & ~~98.1		& SAB(rs)c	& 102	& ~~65 \\
NGC 6744 & ~~9.4		& 27.3	& 10.87	& 0.56		& 53.5	& ~~76.3		& SAB(r)bc	& ~~75		& 139 \\
NGC 7793 & ~~3.6  	& ~~4.9 	& ~~9.25  	& $-$0.60	& 63.5 & 184.4   	& SA(s)d    	& ~~29 	& 265 \\
\hline
\end{tabular*}
\end{table*}

\section{Methods}\label{sec:analysis}
To constrain the distribution of the gas-phase oxygen abundance in the TYPHOON galaxies, we first construct an H$\alpha$ emission line map from the reduced TYPHOON data cubes. We then identify the \HII\ regions in the H$\alpha$ maps using the code \texttt{HIIphot} \citep{thilker00}. The composite emission line fluxes of each \HII\ region are measured from the 2D \texttt{HIIphot} masks and used to derive the properties of each region.

\subsection{Emission Line Fitting}\label{sec:linefluxes}

We measure emission-line fluxes with \texttt{LZIFU} \citep[LaZy-IFU;][]{ho16}, both for every spaxel, to build the emission-line maps, and for the composite spectrum of each \HII\ region. \texttt{LZIFU} is an emission line fitting tool created for processing integral field spectroscopy data. \texttt{LZIFU} uses \texttt{pPXF} \citep{cappellari04, cappellari17} to model and subtract the stellar continuum for each spaxel (or in our case, the composite \HII\ region flux) from the emission line component. Each emission line is fitted with a single Gaussian component using the Levenberg--Marquardt least-squares method. Following the procedure of \citet{ho17}, we fit the stellar continuum using the MIUSCAT simple stellar population models \citep{vazdekis12} with 13 ages (logarithmic scale between 0.063 and 15.85~Gyr) and 3 metallicities ([Fe/H] = -0.71, 0, 0.22).

The emission lines we fit as part of this study are [OII]$\lambda\lambda 3726, 3729$, H$\delta$, H$\gamma$, H$\beta$, [OIII]$\lambda\lambda 4959, 5007$, HeI$\lambda 5876$, [OI]$\lambda 6300$, H$\alpha$, [NII]$\lambda\lambda 6548, 6583$, and [SII]$\lambda\lambda 6717, 6731$. The 2D maps of emission-line fluxes and errors are extracted and used for further analysis. The velocities and velocity dispersions of all the lines are tied to each other. [OIII]$\lambda4959$ and [NII]$\lambda6548$ are not fit independently; where needed, they are set from [OIII]$\lambda5007$ and [NII]$\lambda6583$ using the fixed ratios given by quantum mechanics, as these ratios are independent of physical conditions \citep{gurzadyan97}.

\begin{figure*}
\includegraphics[width=0.32\textwidth]{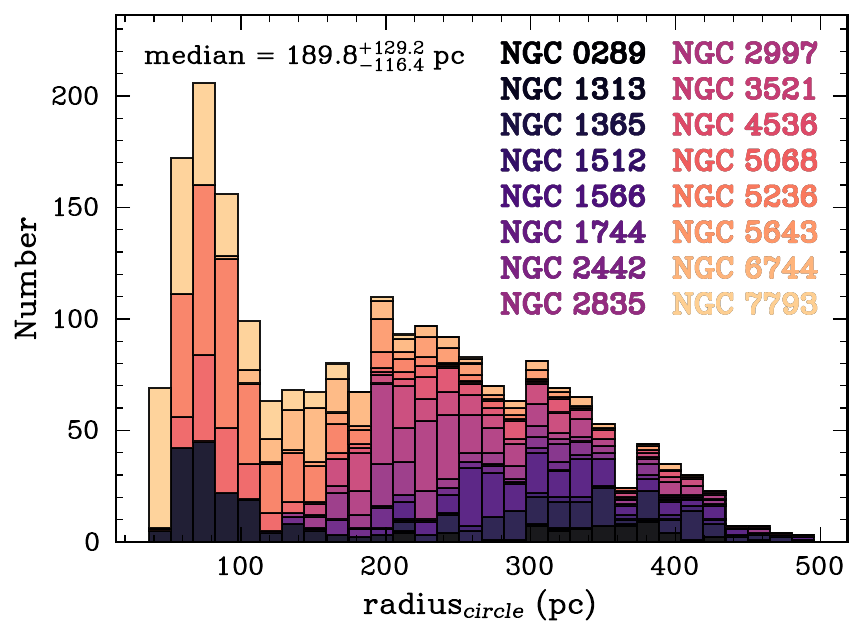}\hfill
\includegraphics[width=0.32\textwidth]{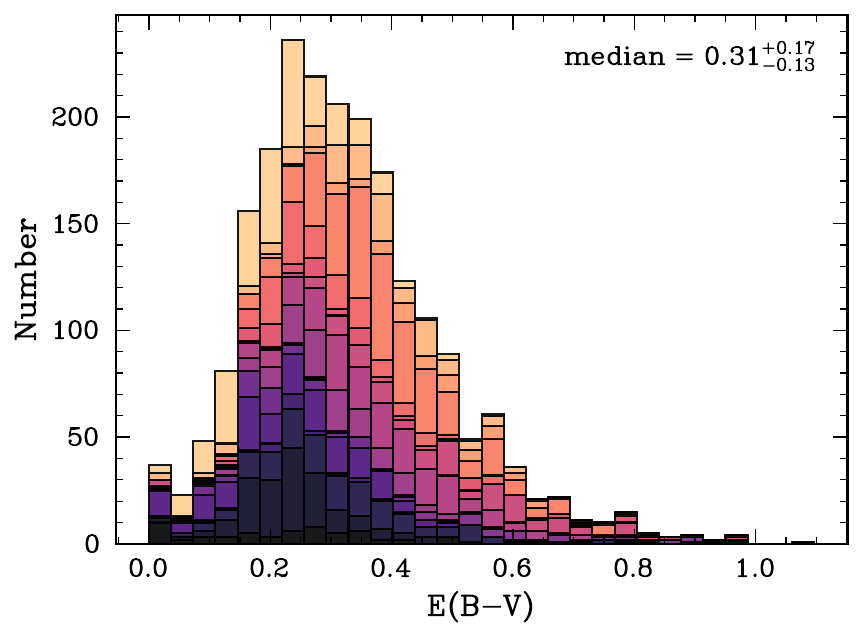}\hfill
\includegraphics[width=0.32\textwidth]{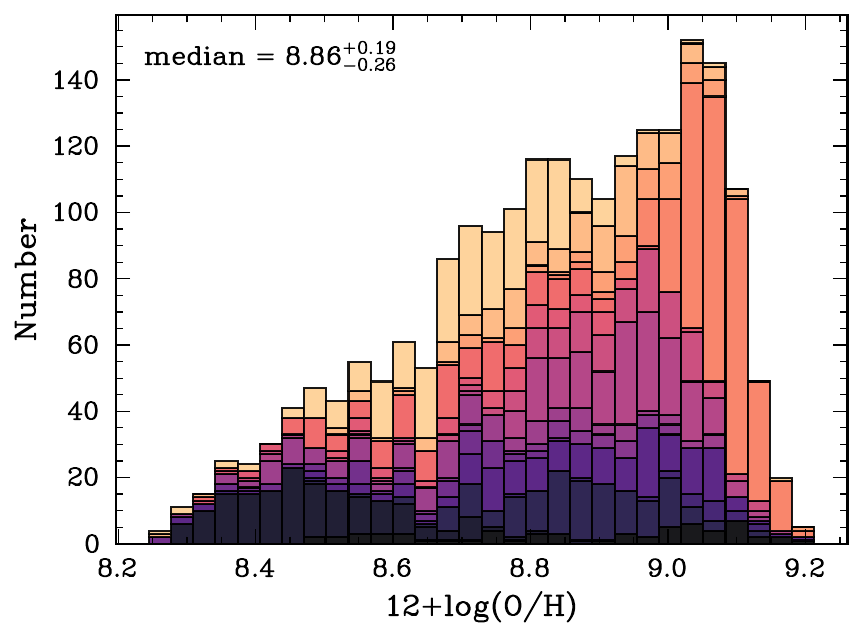}
\par\vspace{2pt}
\includegraphics[width=0.32\textwidth]{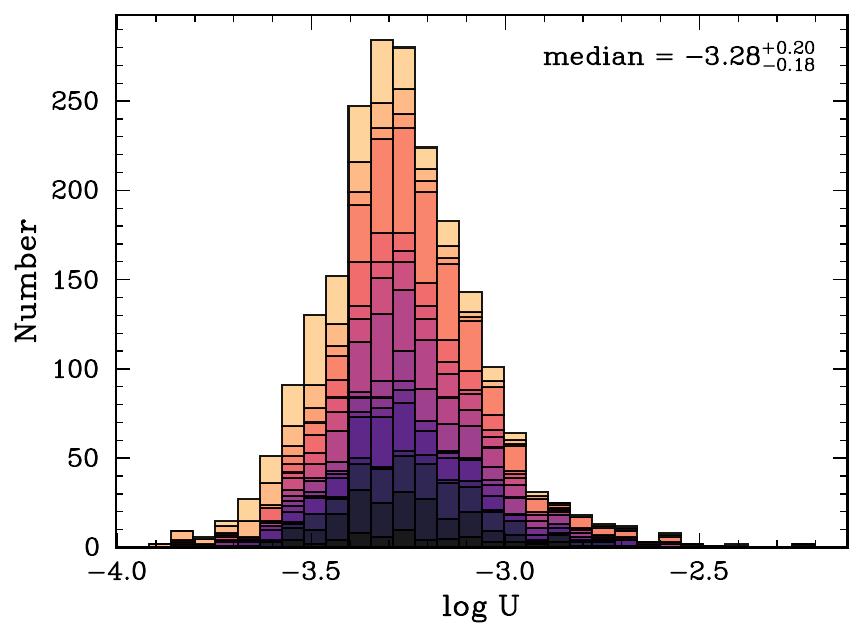}\hfill
\includegraphics[width=0.32\textwidth]{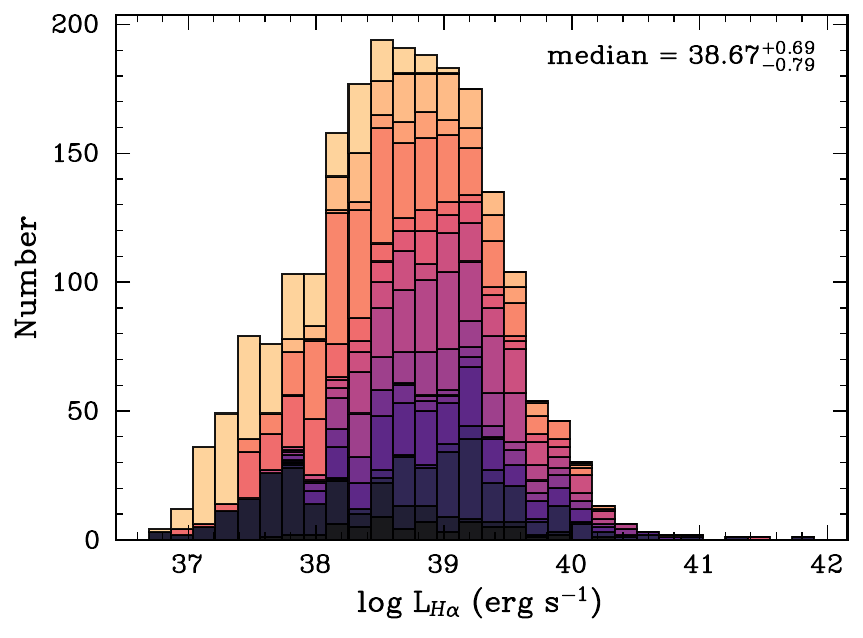}\hfill
\includegraphics[width=0.32\textwidth]{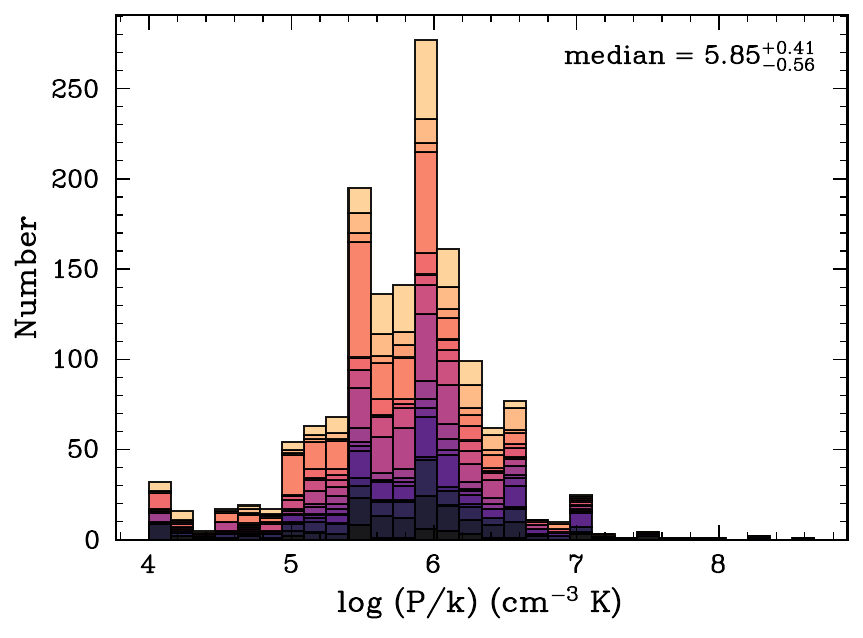}
\caption{Stacked distributions of \HII\ region properties across all sixteen galaxies in the sample, colored by galaxy. Top left: circular-equivalent radius of each \HII\ region, computed from the area of its \texttt{HIIphot} mask (Section~\ref{sec:HIIphot}); the distribution follows the power-law behavior typically seen in \HII\ region size distributions, with the largest sizes concentrated in the most distant galaxies of the sample, consistent with unresolved blending of multiple individual \HII\ regions into larger star-forming complexes. Top middle: dust attenuation, $E(B-V)$, from the Balmer decrement (Section~\ref{sec:extinction}). Top right: gas-phase oxygen abundance, $12+\log({\rm O/H})$, from \n2o2\ (Section~\ref{sec:n2o2}). Bottom left: ionization parameter, $\log U$, from O32 (Section~\ref{sec:ionization}). Bottom middle: dust-corrected \HII\ region H$\alpha$ luminosity. Bottom right: ISM pressure, $\log(P/k)$, from the [SII]-doublet (Section~\ref{sec:pressure}). Each panel gives the median of the pooled full-sample distribution, with the 16th--84th percentile range as its uncertainty.}
\label{fig:radii}
\end{figure*}

\subsection{\HII\ Region Identification}\label{sec:HIIphot}
The emission line fitting from \texttt{LZIFU} (Section~\ref{sec:linefluxes}) is first performed on every pixel in the datacube to construct the H$\alpha$ map. From the H$\alpha$ map (Figure~\ref{fig:galaxies}), the \HII\ regions are identified using the IDL routine \texttt{HIIphot} \citep{thilker00}. \texttt{HIIphot} morphologically isolates \HII\ regions from the diffuse ionized gas (DIG) on the narrowband H$\alpha$ image map and provides a 2D mask that identifies separate regions within the map. \texttt{HIIphot} has been successfully applied to narrowband images and IFS surveys of nearby galaxies to characterize physical properties of \HII\ regions \citep[e.g.,][]{thilker02, helmboldt05, ho17, kreckel19}. Table~\ref{tab:1} lists the number of \HII\ regions in each galaxy that pass our selection criteria (Section~\ref{sec:criteria}).

\texttt{HIIphot} starts from local maxima of the H$\alpha$ flux, which act as seeds, and grows each seed iteratively until a user-specified termination condition is met. The boundary of a region is set by the gradient of the H$\alpha$ surface brightness.

Spectra within each region are re-integrated, and emission-line fluxes are measured by Gaussian profile fitting using \texttt{LZIFU} (Section~\ref{sec:linefluxes}) for the composite \HII\ regions.  We use the measured emission lines from the composite \HII\ regions to report the flux ratios and physical properties. The \texttt{HIIphot} boundaries may still include some diffuse ionized gas associated with each region \citep{thilker00}, which is a possible source of contamination in the line ratios.

Identifying \HII\ regions is difficult, particularly in galaxy centers where sources are crowded. We use \HII\ region masks and composite spectra to increase the S/N of the weak lines and to avoid contamination from emission not powered by young stars (e.g., diffuse ionized gas, shocked gas, AGNs). It is possible that a single \HII\ region that we have defined in our galaxies may in fact be a composite of multiple, poorly resolved individual \HII\ regions. In that case, the derived oxygen abundance and ionization parameter are approximately luminosity-weighted means.

\subsection{Extinction Correction}\label{sec:extinction}

Dust attenuation depends on wavelength, so we correct the emission-line fluxes for extinction. This matters most for diagnostics that use widely separated lines, such as \n2o2. We calculate the Balmer ratio (H$\alpha$/H$\beta$)$_{\rm observed}$ to solve for the color excess $E(B-V)$ using the relationship
\begin{equation}
E(B-V) = \frac{\log \left(\frac{(\mathrm{H}\alpha/\mathrm{H}\beta)_{\rm observed}}{(\mathrm{H}\alpha/\mathrm{H}\beta)_{\rm intrinsic}}\right)}{0.4 \times \left(k(\mathrm{H}\beta) - k(\mathrm{H}\alpha)\right)},
\end{equation}
where $(\mathrm{H}\alpha/\mathrm{H}\beta)_{\rm intrinsic}$ is the intrinsic ratio of 2.86 for case B recombination \citep{osterbrock89} and $k(\mathrm{H}\beta)$ and $k(\mathrm{H}\alpha)$ are the values of the extinction curve at the wavelengths of H$\beta$ and H$\alpha$, respectively. We use the average Milky Way extinction curve, $k(\lambda)$, of \citet{fitzpatrick99} and assume a typical R(V) value of 3.1 to determine the extinction at the wavelength of each emission line ($k(\lambda)=A(\lambda)/E(B-V)$).

Figure~\ref{fig:radii} shows the distribution of color excess $E(B-V)$ for each galaxy in the sample. The median $E(B-V)$ for the entire sample is $0.31^{+0.17}_{-0.13}$.

\subsection{Star-Forming \HII\ Region Selection Criteria}\label{sec:criteria}
\begin{figure*}
\includegraphics[width=\textwidth]{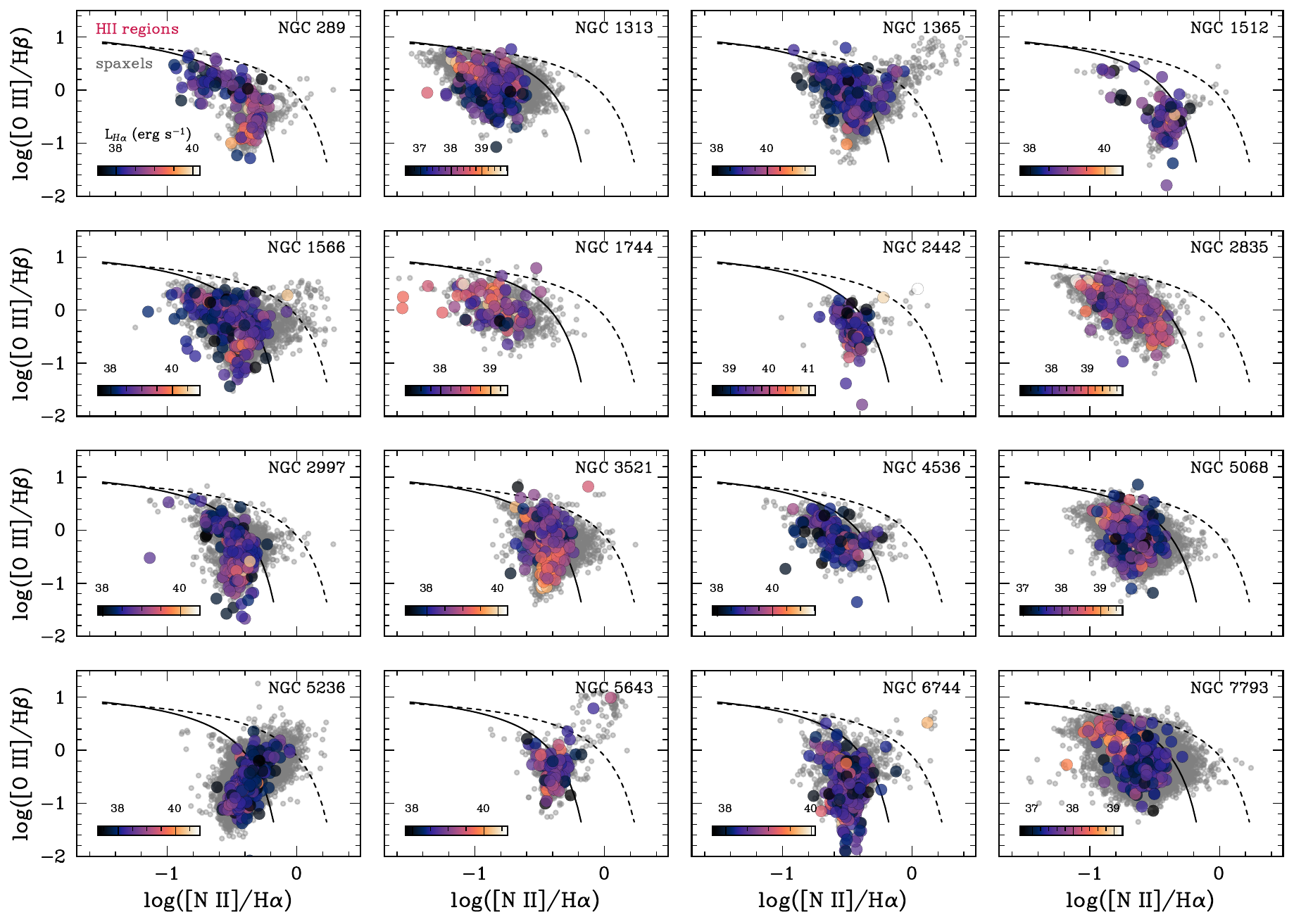}
\caption{BPT diagrams for [OIII]/\Hb\ versus [NII]/\Ha\ for all galaxies in this study. The gray dots show the line ratios for individual spaxels and the colored points show the \HII\ regions with S/N$>$3, colored by their H$\alpha$ luminosity (erg~s$^{-1}$); the color bar is labeled in the first panel, and each panel has its own range. The \citet{kauffmann03} and \citet{kewley01} demarcation lines are shown as solid and dashed lines, respectively. All \HII\ regions that lie above the \citet{kewley01} maximal starburst line are excluded from the remainder of the analysis.}
\label{fig:bpt}
\end{figure*}

We exclude \HII\ regions whose line ratios are inconsistent with photoionization by massive stars, and may instead be dominated by AGN or shocks, using the [N\,\textsc{ii}]/H$\alpha$ versus [O\,\textsc{iii}]/H$\beta$ diagram \citep{baldwin81, veilleux87, kewley01, kauffmann03, kewley06}. We use the theoretical maximum starburst line of \citet{kewley01},
\begin{equation}
\log \left( \frac{\rm [O\,III]}{\rm H\beta}\right) = \frac{0.61}{\log({\rm [N\,II]/H\alpha})-0.47} + 1.19,
\end{equation}
and reject all \HII\ regions that lie above it or have $\log([NII]/H\alpha)\geq0$; line ratios beyond this line cannot be produced by photoionization from young stellar populations alone. We retain the composite regions that lie between the \citet{kewley01} line and the empirical star-forming boundary of \citet{kauffmann03}, whose line ratios are consistent with star formation plus a modest contribution from another ionizing source. These make up 6.1\% of the final sample (130 of 2126 regions). The BPT diagrams are shown in Figure~\ref{fig:bpt}. At the spaxel level, NGC~1365, NGC~1566, and NGC~5643, all of which host Seyfert nuclei, contain a population of spaxels with AGN-like line ratios above the \citet{kewley01} line, concentrated toward their centers. Little of this emission carries over into the \HII\ region catalog: only six, one, and three \HII\ regions in these galaxies, respectively, lie above the \citet{kewley01} line, nearly all within $0.2\,R_{25}$, whereas 4, 2, and 15 percent of their spaxels do. This suggests that \texttt{HIIphot}, which segments compact H$\alpha$-bright peaks, largely avoids the AGN-ionized gas. These few regions are removed by our BPT selection, so no \HII\ region in the final sample lies in the AGN-dominated part of the diagram.

Lastly, we place further selection cuts and exclude \HII\ regions with signal to noise ratios below 3 in the strong emission lines of H$\alpha$, H$\beta$, [OIII], [NII], and [SII]. The lower throughput in the blue part of the spectrograph causes the S/N of the [OII] emission line to be relatively low compared to the other optical emission lines and as a result, we do not place a S/N cut on the [OII] line. However, because we require the [OII] emission lines to calculate metallicity and ionization parameter, we exclude any \HII\ regions which do not have reported [OII] emission as measured by \texttt{LZIFU}. \HII\ regions that satisfy all these criteria are classified as star-forming regions and make up the final selection of \HII\ regions in these galaxies (Table~\ref{tab:1}).

\subsection{Radial Deprojection}\label{sec:deproj}

The galaxies in our sample have inclination and position angles as shown in Table~\ref{tab:1}. Due to the effect of projection of the galactic disks, the spatial distribution of stellar clusters and therefore \HII\ regions is affected. We therefore assume that each galaxy is a flat, axisymmetric disk. Each pixel coordinate is first rotated by the position angle $\theta$ (in degrees) using Equation~\ref{eqn:inclin}, following the procedure of \citet{grasha17a}:
\begin{equation}
\begin{split}
x' = x \cos \theta + y \sin \theta\\
y' = - x \sin \theta + y \cos \theta
\label{eqn:inclin}
\end{split}
\end{equation}
These rotated pixel coordinates are then projected for the line-of-sight inclination angle as given in Equation \ref{eqn:deproj}, where $i$ is the inclination angle of the galaxy (in degrees):
\begin{equation}
\begin{split}
x_{\rm deproj} &= x' \\
y_{\rm deproj} &= \frac{y'}{\cos{i}}
\label{eqn:deproj}
\end{split}
\end{equation}

All radial distances in this paper are inclination-corrected galactocentric distances.

\subsection{The \HII\ Region Population}\label{sec:population}\label{sec:lumfunc}
Figure~\ref{fig:radii} shows the sizes of the \HII\ regions, which we compute as the radius of the circle with the same area as the region's mask. The size distribution follows the expected power law \citep[e.g., ][]{kreckel19}, apart from small-number statistics within each galaxy. Region size depends strongly on the distance of the galaxy. In the most distant galaxies, the regions have the sizes of large star-forming complexes made up of several unresolved \HII\ regions \citep{grasha17a, grasha17b}. Indeed, the median region radius in each galaxy closely tracks the physical resolution of its data (Spearman $\rho=0.98$ between the median radius and the physical scale per pixel), so the \texttt{HIIphot} sizes, and quantities derived from them, are set largely by resolution. \citet{zurita26} show that the cataloging method and the image resolution can strongly affect the derived sizes and the luminosity--size relation of \HII\ regions, even between catalogs of the same galaxy.

\begin{figure*}
\includegraphics[width=\textwidth]{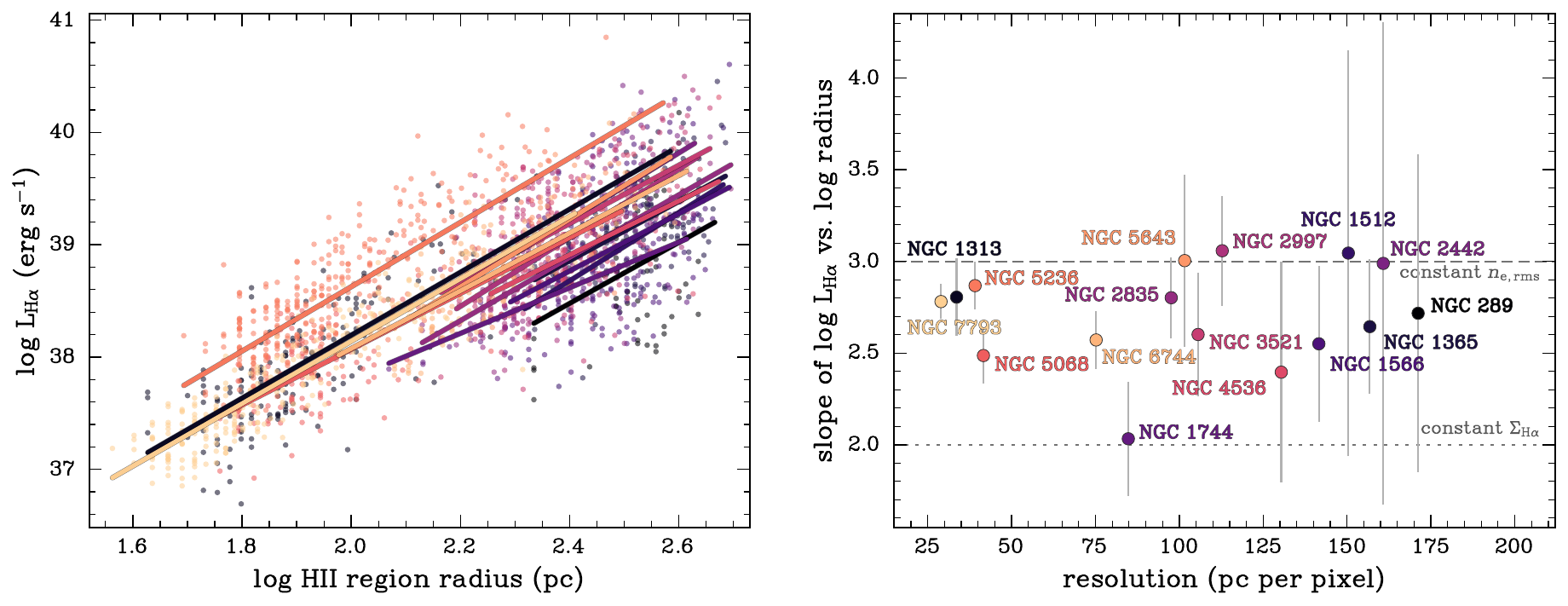}
\caption{\HII\ region H$\alpha$ luminosity as a function of \HII\ region radius. \emph{Left:} regions and least-squares fits for each galaxy, colored by galaxy. \emph{Right:} the slope of each galaxy's fit against the physical resolution of its data, with $1\sigma$ uncertainties from bootstrap resampling. The dashed and dotted lines mark slopes of 3 and 2, expected for a constant rms electron density ($L_{\rm H\alpha}\propto R^3$) and a constant H$\alpha$ surface brightness ($L_{\rm H\alpha}\propto R^2$), respectively. The galaxy names in the right panel identify the colors, which follow Figures~\ref{fig:radii} and~\ref{fig:lumfunc}; the slopes are listed in Table~\ref{tab:sizelum}. The slopes are bounded by these two limiting cases, with no dependence on resolution (Section~\ref{sec:population}).}
\label{fig:Halpha_lum}
\end{figure*}

The median H$\alpha$ luminosity of the sample is $\log L_{\rm H\alpha} = 38.7$~erg~s$^{-1}$ and the median circular radius 190~pc. Figure~\ref{fig:Halpha_lum} shows the H$\alpha$ luminosity as a function of the \HII\ region size. Within each galaxy, $L_{\rm H\alpha}$ scales with radius with slopes between 2.0 and 3.1 (Table~\ref{tab:sizelum}), an error-weighted mean slope of $2.71\pm0.05$ (median 2.75, or 2.83 using H$\alpha$ luminosities uncorrected for extinction), and no dependence on the physical resolution of the data (Spearman $\rho=0.11$). A slope of 3 follows from $L_{\rm H\alpha}\propto n_{\rm e,rms}^2R^3$ for regions of constant rms electron density, while regions of constant H$\alpha$ surface brightness would give a slope of 2 ($L_{\rm H\alpha}\propto R^2$). The slopes of all sixteen galaxies lie between these two limiting cases or within their uncertainties of them. \citet{zurita26} find slopes of 2.9--3.0 for NGC~2403 and NGC~628 at a common resolution of $\sim$45~pc, at the upper end of our range. Our shallower slopes are plausibly due to the blending of neighboring \HII\ regions and of diffuse ionized gas within our larger regions (Section~\ref{sec:HIIphot}), both of which scale with projected area rather than volume. The median size and luminosity are typical of giant \HII\ regions: the median diameter (about 380~pc) is similar to those of 30 Doradus in the LMC (370~pc) and NGC~604 in M33 (400~pc), and the median luminosity ($5\times10^{38}$~erg~s$^{-1}$) to those of Carina in the Milky Way and N66 in the SMC ($6\times10^{38}$~erg~s$^{-1}$ each; \citealt{kennicutt84}, Table~2). Most of the regions in our catalog are therefore giant \HII\ regions or blends of several \HII\ regions.

\begin{table}
\caption{Per-galaxy \HII\ region population properties: the median radius of the \HII\ regions, the slope of the least-squares fit of $\log L_{\rm H\alpha}$ against $\log$ radius (Figure~\ref{fig:Halpha_lum}; $1\sigma$ uncertainty from 1000 bootstrap resamples), and the slope $\alpha$ of the H$\alpha$ luminosity function, $p(L)\propto L^{-\alpha}$ (Figure~\ref{fig:lumfunc}). The last row gives the median radius and the luminosity function slope for all \HII\ regions of the sample together.}
\label{tab:sizelum}
\begin{tabular}{lccc}
\hline
Galaxy & Median radius & Luminosity--size & Luminosity function \\
 & (pc) & slope & slope $\alpha$ \\
\hline
NGC~289 & 348 & $2.72\pm0.87$ & $1.72\pm0.24$ \\
NGC~1313 & 78 & $2.81\pm0.21$ & $1.60\pm0.08$ \\
NGC~1365 & 331 & $2.64\pm0.37$ & $1.80\pm0.10$ \\
NGC~1512 & 350 & $3.05\pm1.11$ & $1.68\pm0.23$ \\
NGC~1566 & 299 & $2.55\pm0.43$ & $1.68\pm0.13$ \\
NGC~1744 & 214 & $2.03\pm0.31$ & $1.45\pm0.11$ \\
NGC~2442 & 339 & $2.99\pm1.32$ & $1.60\pm0.12$ \\
NGC~2835 & 213 & $2.80\pm0.22$ & $1.43\pm0.12$ \\
NGC~2997 & 238 & $3.06\pm0.30$ & $2.14\pm0.11$ \\
NGC~3521 & 223 & $2.60\pm0.34$ & $1.46\pm0.10$ \\
NGC~4536 & 270 & $2.40\pm0.60$ & $1.58\pm0.11$ \\
NGC~5068 & 88 & $2.49\pm0.15$ & $1.53\pm0.11$ \\
NGC~5236 & 91 & $2.87\pm0.13$ & $1.81\pm0.10$ \\
NGC~5643 & 222 & $3.00\pm0.47$ & $2.04\pm0.22$ \\
NGC~6744 & 170 & $2.57\pm0.16$ & $2.31\pm0.20$ \\
NGC~7793 & 67 & $2.78\pm0.10$ & $1.49\pm0.09$ \\
\hline
All regions & 190 & -- & $1.89\pm0.06$ \\
\hline
\end{tabular}
\end{table}

\begin{figure*}
\includegraphics[width=\textwidth]{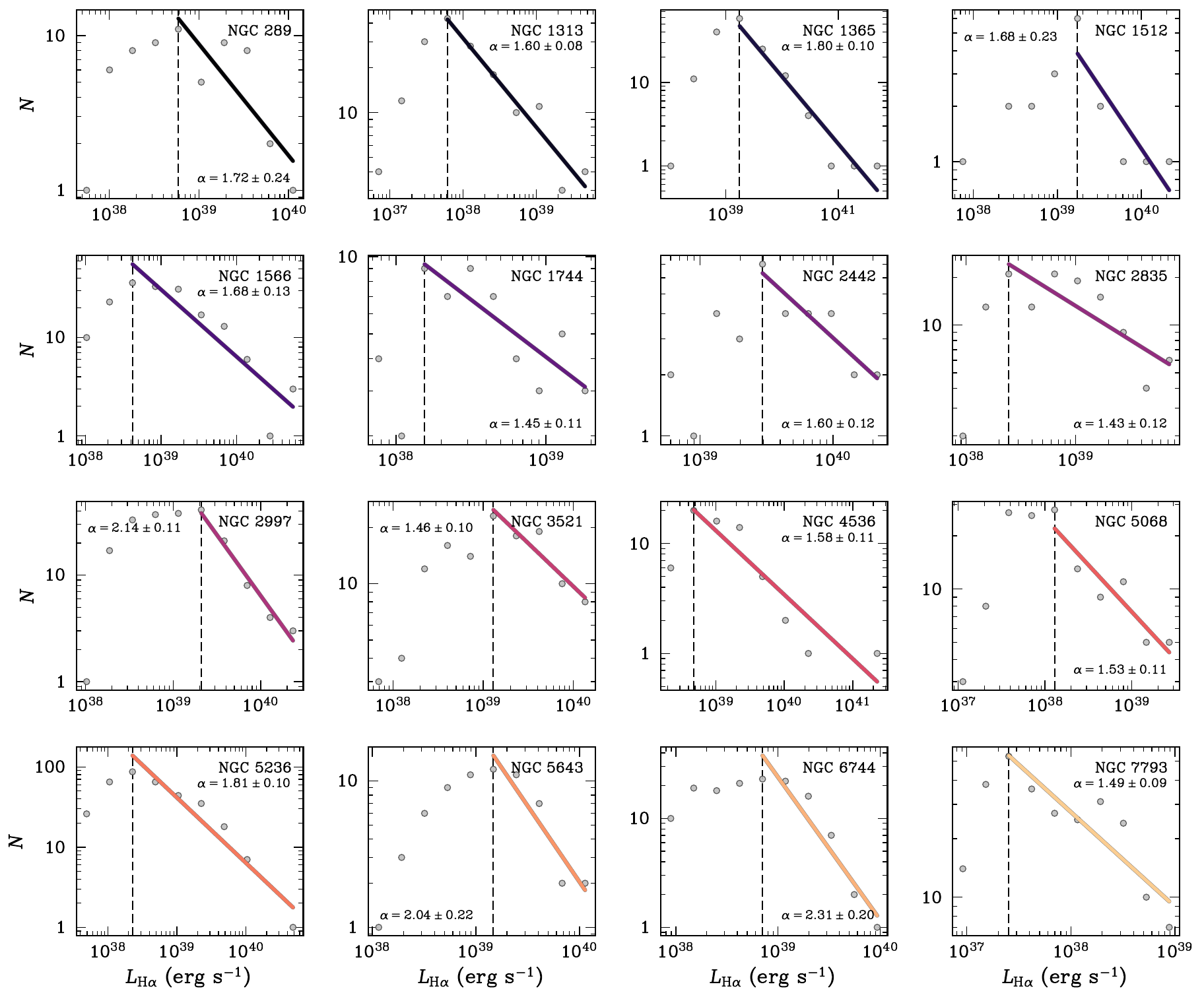}
\caption{\HII\ region H$\alpha$ luminosity function for each of the sixteen TYPHOON galaxies (points), with the completeness/turnover luminosity $L_{\rm min}$ (vertical dashed line) taken as the peak of the log-binned histogram and a least-squares power-law fit (solid line) to the bins beyond it; the fitted slope $\alpha$ (where $p(L)\propto L^{-\alpha}$) and its uncertainty are labeled in each panel.}
\label{fig:lumfunc}
\end{figure*}

We quantify the luminosity distribution of the \HII\ regions in each galaxy through its H$\alpha$ luminosity function (LF), following the approach used throughout the LF literature \citep[e.g.,][]{santoro22}. We bin the dust-corrected H$\alpha$ luminosities into a log-spaced histogram, take its peak as the completeness luminosity $L_{\rm min}$, and fit a straight line by ordinary least-squares (OLS) regression to the bins above it, expressed as $p(L)\propto L^{-\alpha}$ (Figure~\ref{fig:lumfunc}). The slopes (Table~\ref{tab:sizelum}) range from $\alpha=1.43$ (NGC~2835) to $2.31$ (NGC~6744), with a mean of $\langle\alpha\rangle=1.71\pm0.26$; fitting all 2126 regions together gives $\alpha=1.89\pm0.06$. These agree closely with the mean slope of $1.73\pm0.15$ for the PHANGS--MUSE galaxies \citep{santoro22} and with the single power-law slopes of $\eta\approx1.7$ found by \citet{zurita26} for NGC~2403 and NGC~628, indicating that our identification recovers a realistic population. Our larger galaxy-to-galaxy scatter is consistent with our smaller samples (a median of $\sim$130 regions per galaxy, against several hundred to a few thousand in PHANGS--MUSE), with NGC~289 and NGC~1512 the least constrained. In the more distant galaxies the completeness limit lies above $10^{38}$~erg~s$^{-1}$, so their fits probe mostly the luminous end, where \citet{zurita26} find that the LF steepens; that our slopes remain close to 1.7 is consistent with the blending of neighboring regions (Section~\ref{sec:HIIphot}).

\section{\HII\ Region Physical Conditions}\label{sec:props}
Spatially resolved spectroscopy allows us to derive the fundamental physical conditions of individual \HII\ regions across the TYPHOON galaxy sample. From the emission-line fluxes we compute the gas-phase oxygen abundance, ionization parameter, and ISM pressure. Unless otherwise stated, all derived quantities are measured on a per–\HII-region basis using line fluxes corrected for extinction via the Balmer decrement. Metallicity uncertainties are estimated with \texttt{pyMCZ} \citep{bianco16} from 2000 Monte Carlo realizations of the line fluxes drawn from their measurement errors.

\subsection{Gas-Phase Oxygen Abundance}\label{sec:n2o2}
\begin{figure*}
\includegraphics[width=\textwidth]{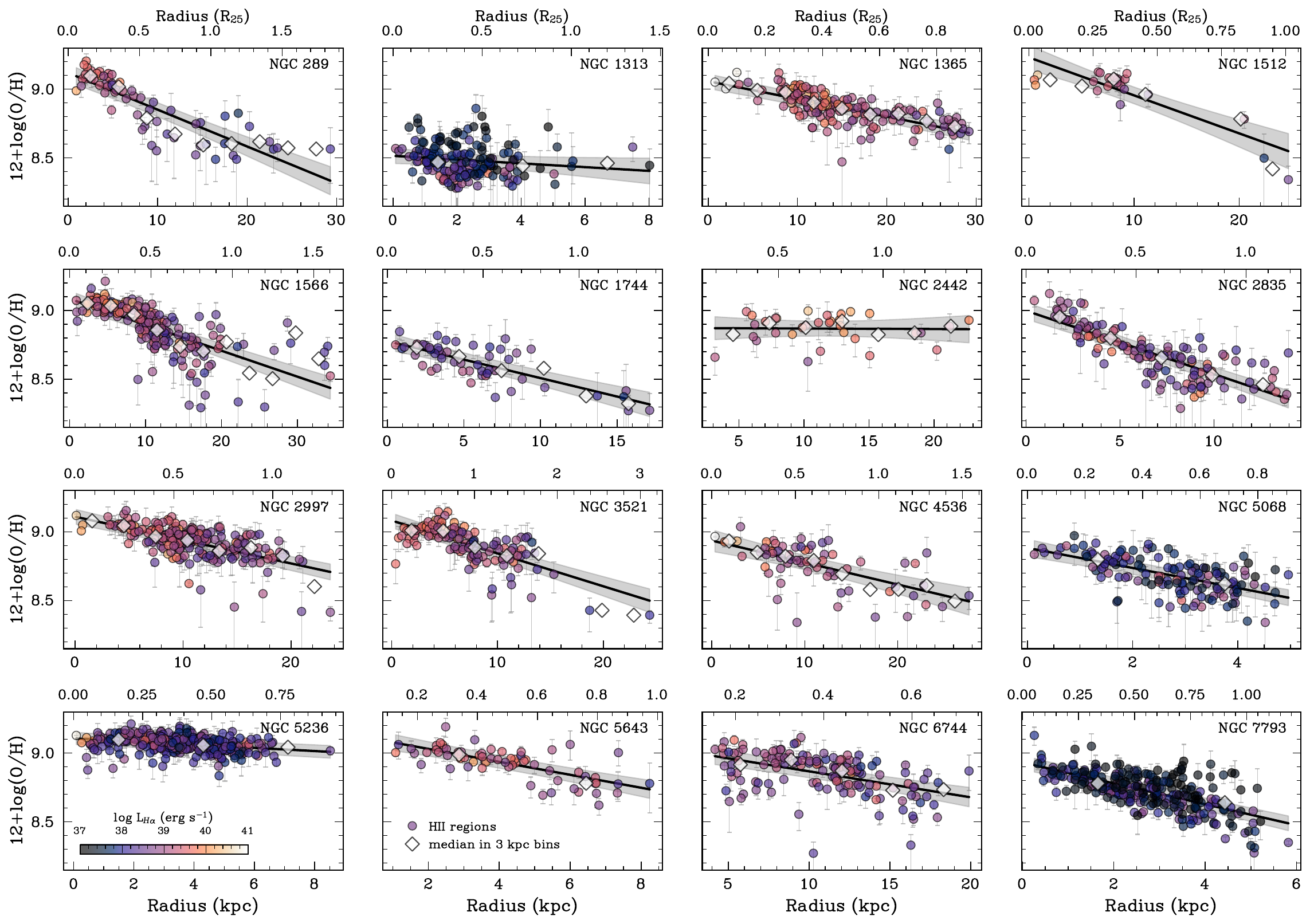}
\caption{Profiles of the \n2o2-based gas-phase oxygen abundance as a function of galactocentric radius for each galaxy in the sample, colored by H$\alpha$ luminosity. The solid line shows the linear fit to the radial gradient (a weighted least-squares fit; coefficients listed in Table~\ref{tab:gradients_hii}) and diamonds show the median in radial bins of approximately 3~kpc.
}
\label{fig:metallicity_gradient}
\end{figure*}

We derive oxygen abundances with the \n2o2\ diagnostic, [NII]$\lambda$6583/[OII]$\lambda\lambda$3726,3729 \citep{kewley02}, computed with the Monte Carlo code \texttt{pyMCZ} \citep{bianco16}. The \n2o2\ calibration offers several advantages: it relies on bright lines largely unaffected by underlying stellar absorption, and because the ionization potentials of N$^+$ and O$^+$ are similar, it is only weakly sensitive to ionization parameter and ISM pressure \citep{kewley19_araa}. Spatially resolved observations of the giant \HII\ region NGC~604 confirm this: the \n2o2\ ratio is nearly constant across the nebula, whereas ionization-sensitive ratios such as O32 vary strongly \citep{garner26}. Lastly, the \n2o2\ diagnostic is also minimally affected by DIG contamination \citep{zhang17}. Although different strong-line diagnostics yield systematically offset absolute metallicities \citep[e.g.,][]{kewley08}, their \textit{relative} values are typically consistent across calibrations \citep{ho17, poetrodjojo21}. Comparisons with blue supergiant metallicities in M83 find \n2o2\ abundances 0.2--0.3~dex above the stellar values at high metallicity, so our absolute abundances may be offset from that scale \citep{bresolin16, kudritzki24}. Our conclusions rest on relative abundances, so such an offset matters less, and Appendix~\ref{sec:appendix_calibrator} repeats the $\Delta$(O/H)--$\log U$ analysis with 16 calibrators.
The gradients, residuals, and azimuthal structure we study depend on relative metallicity variations and are therefore relatively insensitive to the absolute calibration. Figure~\ref{fig:galaxies} maps the resulting \n2o2-based metallicities for NGC~6744 (with the remaining galaxies shown in Figure~\ref{fig:gal_gallery}--\ref{fig:gal_gallery4}), which display negative or flat radial gradients, the negative ones consistent with inside-out disk enrichment \citep[e.g.,][]{vila-costas92, boissier99}. A linear fit to the radial gas-phase metallicity gradient is shown in Figure~\ref{fig:metallicity_gradient}.

\subsection{Ionization Parameter}\label{sec:ionization}

The ionization parameter quantifies the relative strength of the ionizing radiation field within an \HII\ region, defined as
\begin{equation}
U = \frac{Q(H^0)}{4\pi R^2 n_H c},
\label{eq:ionization}
\end{equation}
where $Q(H^0)$ is the hydrogen-ionizing photon rate, $R$ the Strömgren radius, $n_H$ the hydrogen density, and $c$ the speed of light.
Larger values of $U$ indicate a higher ionizing-photon flux or lower gas density.
In practice, the interpretation of $U$ is complicated by degeneracies with the hardness of the stellar continuum, the mass of the ionizing cluster, and the intrinsic asymmetry of real nebulae \citep[e.g.,][]{pellegrini12}.
While integrated galaxy spectra show a global anticorrelation between metallicity and ionization parameter \citep{dopita86}, such a relation weakens in spatially resolved data \citep{garnett97, dors11}.

We estimate the ionization parameter using the O32 diagnostic, [OIII]$\lambda$5007/([OII]$\lambda$3726+[OII]$\lambda$3729), using the relation between O32, $U$, and metallicity of \citet{kewley02}.
Because TYPHOON does not cover the red [SIII]$\lambda\lambda$9069,9532 lines, we compute $U$ from O32 at each region's own \n2o2\ metallicity. The ionization parameter of each region therefore depends on its own \n2o2\ abundance, and the two quantities share the [O\,\textsc{ii}]$\lambda3727$ line, which we return to in Section~\ref{sec:dOH_logU}.
Figure~\ref{fig:galaxies} shows the resulting ionization-parameter map for NGC~6744. Radial $U$ gradients are shallow in most galaxies of the sample (Section~\ref{sec:qgradients}), as in other nearby systems \citep{dopita00, kreckel19}.
Different ionic species trace different zones within each nebula, so $U$ values from other line sets can differ systematically from ours (see Section~\ref{sec:discussion_1} and \citealt{ji22}).

\subsection{ISM Pressure}\label{sec:pressure}
Nebular emission-line ratios depend on both the density and temperature structure of the gas, which together determine its pressure. We measure the ISM pressure, $\log(P/k)$ in K~cm$^{-3}$, for each \HII\ region by matching its [S\,\textsc{ii}]$\lambda6717$/[S\,\textsc{ii}]$\lambda6731$ ratio to the model grids of \citet{kewley19_apj} at the region's metallicity and ionization parameter (Sections~\ref{sec:n2o2} and~\ref{sec:ionization}), interpolating linearly between grid points. \HII\ regions with [SII]6717/[SII]6731 ratios outside the model grid ($4<\log(P/k)<9$) are excluded from analyses involving pressure. This affects 30\% of regions (626 of 2126), all of which lie at the low-pressure end: their ratios exceed the largest value in the grid (1.46), near the theoretical low-density limit, where the [S\,\textsc{ii}] doublet loses its sensitivity to density ($n_e\lesssim50$~cm$^{-3}$; e.g.\ \citealt{zurita26}). These regions have systematically lower [SII] signal-to-noise than those retained, consistent with low-density gas whose ratios are scattered beyond the limit by measurement noise. The pressure sample is therefore biased against the lowest-pressure regions.

The [SII]$\lambda\lambda 6717, 6731$ ratio itself depends only weakly on the gas-phase metallicity, but converting it to a density or pressure does not. Because metals dominate the cooling, the electron temperature, and therefore the pressure at a given density, decreases with increasing metallicity, so we match the ratio to the model grids at each region's metallicity and ionization parameter.  In these galaxies the [SII] ratios lie close to the low-density limit, where the ratio constrains the density poorly, so the pressure inferred from the model grids is uncertain at the low end \citep{kewley19_apj}.

We derive electron densities in the same way, matching the [S\,\textsc{ii}]$\lambda6717$/[S\,\textsc{ii}]$\lambda6731$ ratio to the density grid of \citet{kewley19_apj} at each region's metallicity and ionization parameter. For the regions within the grid, the per-galaxy median densities are 35--97~cm$^{-3}$, similar to the in situ densities of the \HII\ regions in NGC~2403 and NGC~628 (median $\sim$45~cm$^{-3}$; \citealt{zurita26}).

\section{Results}\label{sec:results}

\subsection{ISM Radial Gradients}\label{sec:gradients}

\subsubsection{Gas-Phase Oxygen Abundance Gradients}\label{sec:metgradients}
We present radial profiles of the gas-phase oxygen abundance in Figure~\ref{fig:metallicity_gradient}. The \HII\ regions extend beyond $R_{25}$ in 11 of the 16 galaxies, and out to $3.1\,R_{25}$ in NGC~3521. We fit a straight line to the radial profile of each galaxy by a weighted least squares. We also show the median in radial bins of approximately 3~kpc, which agrees well with the linear fit. In NGC~1566, the gradient flattens beyond $\sim$15~kpc. Such outer-disk flattening is seen in other spiral galaxies \citep{worthey05, vlajic09, bresolin09, grasha22, kewley26}. In simulations, the break radius between a steep inner and a flat outer gradient lies where the mixing time-scale exceeds the enrichment time-scale by about a factor of ten \citep{hemler21, garcia23}, and the flattening may also reflect radial mixing or the inflow of gas onto the outer disk. NGC~5236 has one of the shallowest gradients in the sample, with very low scatter about the linear fit; together with NGC~1313 and NGC~2442, it is one of the three flattest gradients normalized to the disk size, which we discuss in Section~\ref{sec:discussion_comparison}. NGC~1313 has a nearly flat gradient ($-0.014\pm0.007$~dex~kpc$^{-1}$), in good agreement with earlier long-slit spectroscopy that found little or no radial gradient \citep{walsh97} and with the gradient of $-0.016\pm0.008$~dex~kpc$^{-1}$ derived from those \HII\ regions with the \citet{pettini04} calibration \citep{hernandez22}. In contrast, the young massive clusters in NGC~1313 show a steep stellar iron gradient of $-0.124\pm0.034$~dex~kpc$^{-1}$ \citep{hernandez22}, much steeper than its nearly flat gas-phase gradient. The fitted intercept and gradient for each galaxy are listed in Table~\ref{tab:gradients_hii}.

\begin{table*}
\footnotesize
\caption{Radial gradients of the \HII\ regions.}
\label{tab:gradients_hii}
\begin{tabular*}{\textwidth}{@{\extracolsep{\fill}}lcccccccc}
\hline
 & \multicolumn{3}{c}{Gas-phase metallicity} & & \multicolumn{3}{c}{Ionization parameter} \\
 & \multicolumn{3}{c}{\n2o2 \citep{kewley02}, Figure~\ref{fig:metallicity_gradient}} & & \multicolumn{3}{c}{O32 \citep{kewley02}, Figure~\ref{fig:ionization_gradient}} \\
\cline{2-4} \cline{6-8}\noalign{\smallskip}
Galaxy & Intercept value & Gradient & Gradient && Intercept value & Gradient & Gradient \\
& (log(O/H)+12) & (dex/kpc) & (dex/R$_{25}$) && (log $U$) & (dex/kpc) & (dex/R$_{25}$) \\
\hline
NGC 289 & $9.12\pm0.02$ & $-0.027\pm0.002$ & $-0.43\pm0.04$ && $-3.24\pm0.04$ & $0.001\pm0.004$ & $0.02\pm0.06$ \\
NGC 1313 & $8.515\pm0.019$ & $-0.014\pm0.007$ & $-0.08\pm0.04$ && $-3.28\pm0.03$ & $0.005\pm0.011$ & $0.03\pm0.06$ \\
NGC 1365 & $9.057\pm0.017$ & $-0.0128\pm0.0010$ & $-0.41\pm0.03$ && $-3.12\pm0.04$ & $-0.006\pm0.002$ & $-0.21\pm0.07$ \\
NGC 1512 & $9.23\pm0.04$ & $-0.028\pm0.004$ & $-0.67\pm0.09$ && $-3.25\pm0.08$ & $0.006\pm0.007$ & $0.15\pm0.17$ \\
NGC 1566 & $9.084\pm0.020$ & $-0.0189\pm0.0015$ & $-0.40\pm0.03$ && $-3.26\pm0.03$ & $-0.002\pm0.002$ & $-0.03\pm0.05$ \\
NGC 1744 & $8.78\pm0.02$ & $-0.027\pm0.003$ & $-0.34\pm0.04$ && $-3.15\pm0.07$ & $-0.004\pm0.010$ & $-0.05\pm0.12$ \\
NGC 2442 & $8.87\pm0.05$ & $0.000\pm0.004$ & $-0.01\pm0.06$ && $-3.48\pm0.08$ & $0.012\pm0.006$ & $0.19\pm0.10$ \\
NGC 2835 & $9.00\pm0.02$ & $-0.046\pm0.003$ & $-0.54\pm0.04$ && $-3.19\pm0.04$ & $0.004\pm0.005$ & $0.04\pm0.06$ \\
NGC 2997 & $9.110\pm0.017$ & $-0.0170\pm0.0015$ & $-0.31\pm0.03$ && $-3.38\pm0.03$ & $0.013\pm0.003$ & $0.23\pm0.05$ \\
NGC 3521 & $9.082\pm0.018$ & $-0.024\pm0.002$ & $-0.187\pm0.017$ && $-3.27\pm0.03$ & $0.000\pm0.004$ & $0.00\pm0.03$ \\
NGC 4536 & $8.94\pm0.03$ & $-0.016\pm0.003$ & $-0.29\pm0.05$ && $-3.33\pm0.05$ & $0.003\pm0.004$ & $0.05\pm0.07$ \\
NGC 5068 & $8.88\pm0.02$ & $-0.073\pm0.008$ & $-0.40\pm0.05$ && $-3.32\pm0.05$ & $0.008\pm0.015$ & $0.05\pm0.08$ \\
NGC 5236 & $9.107\pm0.007$ & $-0.0115\pm0.0019$ & $-0.106\pm0.018$ && $-3.11\pm0.03$ & $-0.025\pm0.007$ & $-0.23\pm0.06$ \\
NGC 5643 & $9.12\pm0.03$ & $-0.047\pm0.006$ & $-0.40\pm0.05$ && $-3.17\pm0.09$ & $-0.028\pm0.019$ & $-0.23\pm0.16$ \\
NGC 6744 & $9.06\pm0.03$ & $-0.019\pm0.003$ & $-0.52\pm0.08$ && $-3.60\pm0.05$ & $0.016\pm0.005$ & $0.43\pm0.13$ \\
NGC 7793 & $8.932\pm0.015$ & $-0.076\pm0.005$ & $-0.37\pm0.03$ && $-3.39\pm0.03$ & $0.015\pm0.010$ & $0.07\pm0.05$ \\
\hline
\end{tabular*}
\end{table*}

The linear fits in Table~\ref{tab:gradients_hii} describe each disk with a single slope. To test whether this hides differences in the inner disks, Table~\ref{tab:inner_gradients} lists gradients fit, with the same method, only to the \HII\ regions within 6 and 10~kpc of the center. In NGC~1566 and NGC~3521, the inner 6~kpc are flat or rising ($+0.005\pm0.007$ and $+0.010\pm0.006$~dex~kpc$^{-1}$), compared with full-disk gradients of $-0.019$ and $-0.024$~dex~kpc$^{-1}$, and NGC~6744 is flat within 10~kpc ($+0.008\pm0.010$~dex~kpc$^{-1}$). NGC~2835 is instead steeper in its inner disk ($-0.074\pm0.008$ against $-0.046\pm0.003$~dex~kpc$^{-1}$), as is NGC~289 within 10~kpc ($-0.047\pm0.005$ against $-0.027\pm0.002$~dex~kpc$^{-1}$), whose profile flattens in the outer disk (Figure~\ref{fig:metallicity_gradient}). The steeper inner and flatter outer profiles of NGC~2835 and NGC~289 resemble the quadratic and broken profiles found in a simulated Milky Way analogue \citep{buder25}. The inner gradients of the remaining galaxies are consistent with their full-disk values. In the smallest disks of the sample (NGC~1313, NGC~5068, NGC~5236, NGC~5643, and NGC~7793), nearly all of the regions lie within 6--10~kpc, so an inner fit adds no information. The centers of galaxies are also where source crowding and the blending of neighboring \HII\ regions are most severe (Section~\ref{sec:HIIphot}), so the inner gradients of the more distant galaxies should be interpreted with care.

\begin{table}
\caption{Metallicity gradients of the inner disk. The full-disk gradient (Table~\ref{tab:gradients_hii}) is compared with fits to the \HII\ regions within 6 and 10~kpc of the center, using the same method. An inner fit is given only where at least ten regions lie both inside and beyond the radial cut.}
\label{tab:inner_gradients}
\begin{tabular}{lccc}
\hline
Galaxy & Full disk & $R<6$~kpc & $R<10$~kpc \\
 & (dex/kpc) & (dex/kpc) & (dex/kpc) \\
\hline
NGC~289 & $-0.027\pm0.002$ & $-0.021\pm0.009$ & $-0.047\pm0.005$ \\
NGC~1313 & $-0.014\pm0.007$ & -- & -- \\
NGC~1365 & $-0.013\pm0.001$ & -- & $-0.012\pm0.004$ \\
NGC~1512 & $-0.028\pm0.004$ & -- & -- \\
NGC~1566 & $-0.019\pm0.002$ & $+0.005\pm0.007$ & $-0.017\pm0.004$ \\
NGC~1744 & $-0.027\pm0.003$ & $-0.031\pm0.010$ & -- \\
NGC~2442 & $0.000\pm0.004$ & -- & $+0.019\pm0.016$ \\
NGC~2835 & $-0.046\pm0.003$ & $-0.074\pm0.008$ & $-0.061\pm0.004$ \\
NGC~2997 & $-0.017\pm0.002$ & $-0.009\pm0.007$ & $-0.019\pm0.003$ \\
NGC~3521 & $-0.024\pm0.002$ & $+0.010\pm0.006$ & $-0.024\pm0.004$ \\
NGC~4536 & $-0.016\pm0.003$ & $-0.023\pm0.012$ & $-0.022\pm0.010$ \\
NGC~5068 & $-0.073\pm0.008$ & -- & -- \\
NGC~5236 & $-0.012\pm0.002$ & $-0.012\pm0.002$ & -- \\
NGC~5643 & $-0.047\pm0.006$ & $-0.045\pm0.008$ & -- \\
NGC~6744 & $-0.019\pm0.003$ & $-0.065\pm0.063$ & $+0.008\pm0.010$ \\
NGC~7793 & $-0.076\pm0.005$ & -- & -- \\
\hline
\end{tabular}
\end{table}

\subsubsection{Ionization Parameter Gradients}\label{sec:qgradients}
\begin{figure*}
\includegraphics[width=\textwidth]{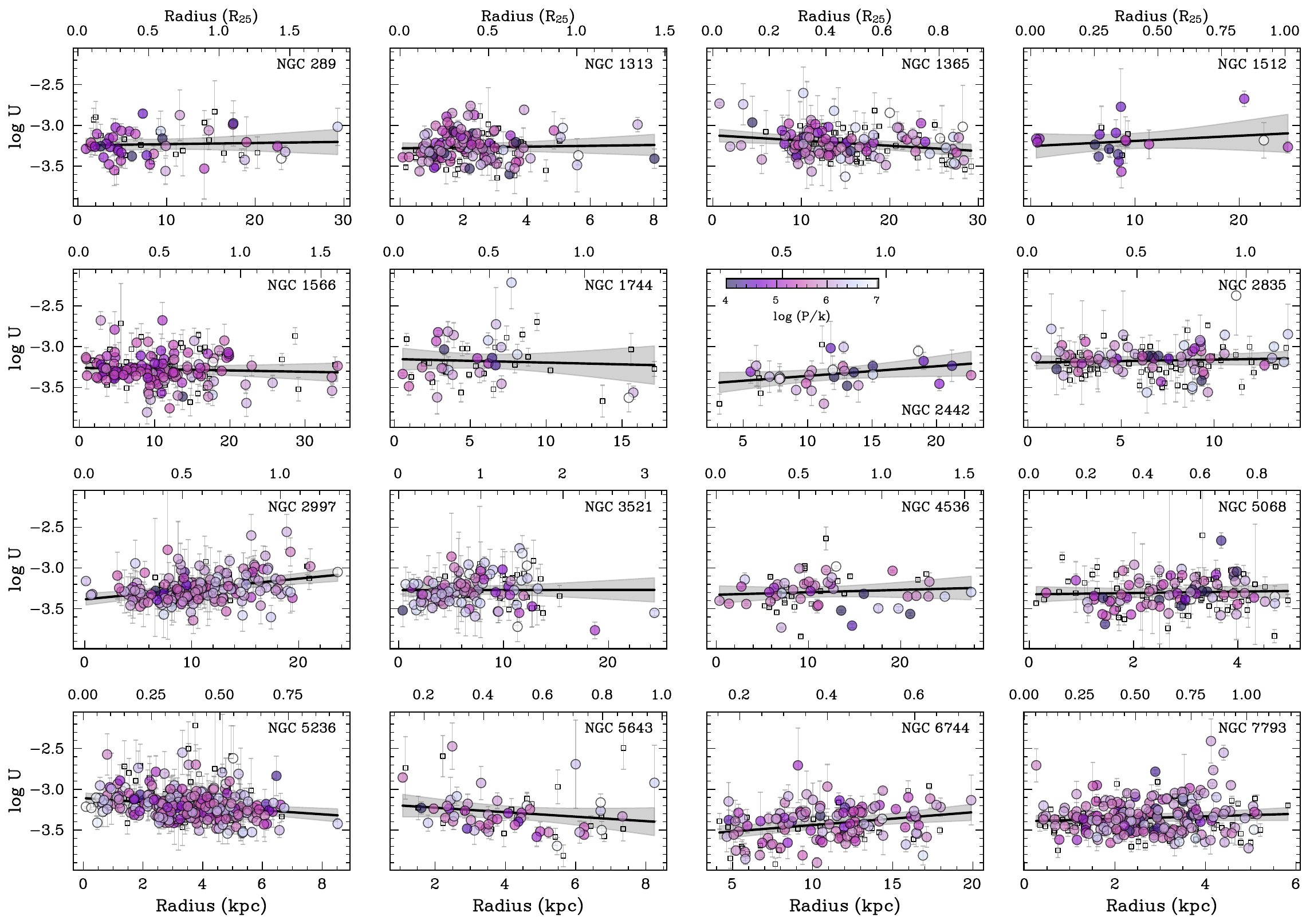}
\caption{Radial profiles of the ionization parameter $U$ (O32 diagnostic) for each galaxy in the sample, colored by ISM pressure, log($P/k$); open squares mark \HII\ regions with no valid $P/k$ measurement. The solid line is a weighted least-squares linear fit to the radial gradient. In contrast to the metallicity gradients (Figure~\ref{fig:metallicity_gradient}), the ionization parameter shows little radial dependence in most galaxies of the sample.}
\label{fig:ionization_gradient}
\end{figure*}

Figure~\ref{fig:ionization_gradient} presents the radial profiles of the ionization parameter $U$ using the [OIII]/[OII] emission line ratios. As for the metallicity, the linear fit is a weighted least-squares fit. Most ionization-parameter gradients are shallow, much shallower than the metallicity gradients, as also found in prior studies \citep{poetrodjojo18, kreckel19}. The exceptions are NGC~6744 and NGC~5236, whose ionization gradients are comparable to or steeper than their metallicity gradients. The fitted gradients are listed in Table~\ref{tab:gradients_hii}.

\subsubsection{Residual Metallicity}\label{sec:delOH}
For each galaxy, we measure the deviation in oxygen abundance from its linear radial metallicity gradient (Table~\ref{tab:gradients_hii}), $\Delta({\rm O/H}) = 12+\log({\rm O/H}) - [12+\log({\rm O/H})]_{\rm grad}(r)$, in dex. This removes the dominant large-scale chemical trend and isolates local variations about the disk's mean radial abundance profile; Figure~\ref{fig:galaxies} and the gallery in Appendix~\ref{sec:appendix_gallery} map $\Delta$(O/H) for every galaxy. Part of the scatter in $\Delta$(O/H) is associated with dust: pooling all 16 galaxies, $\Delta$(O/H) shows a weak \emph{anti}correlation with $E(B-V)$ (Spearman $\rho=-0.07$, $p=0.002$, $N=2126$ \HII\ regions), i.e.\ dustier regions tend to lie slightly \emph{below} their galaxy's radial metallicity trend. This sense is consistent across the sample, with 7 of the 16 galaxies individually showing a significant negative correlation and none showing a significant positive one. This is plausibly a signature of residual, imperfectly corrected differential extinction in the widely separated emission lines used by the \n2o2\ diagnostic \citep[see also][]{ji22}.

\subsection{The Residual Metallicity--Ionization Parameter Relation}\label{sec:dOH_logU}
\begin{figure*}
\includegraphics[width=\textwidth]{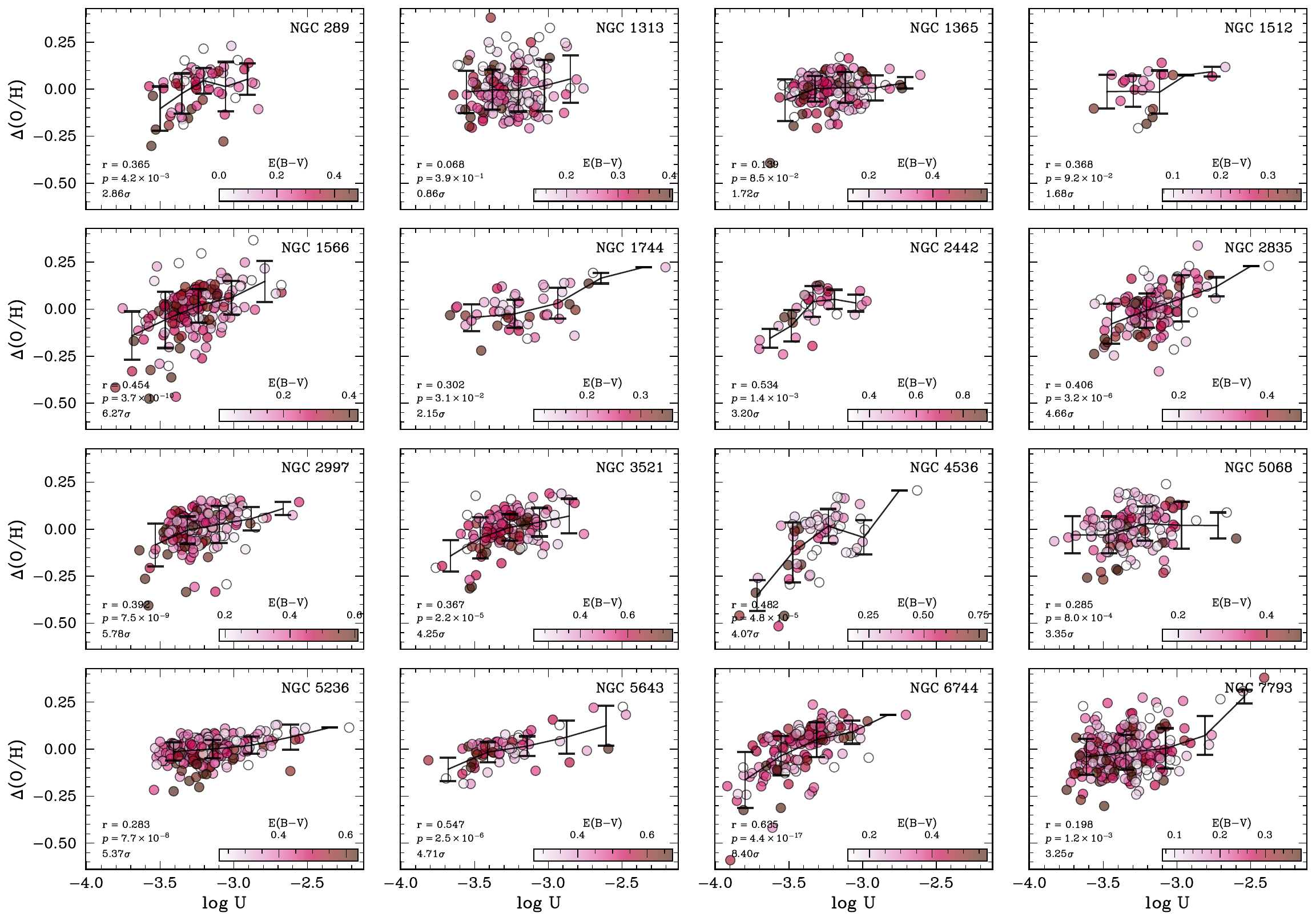}
\caption{Galaxy-by-galaxy residual metallicity $\Delta$(O/H) as a function of ionization parameter $\log U$, after removal of each galaxy's radial metallicity gradient. Points are color-coded by dust attenuation, $E(B-V)$, and black symbols with error bars show the median and spread in bins of $\log U$. Each panel reports the Pearson correlation coefficient $r$ and the corresponding $p$-value; the number in the lower-left corner gives the significance in Gaussian $\sigma$ units. The correlation is positive in every galaxy, but most of it is produced by correlated measurement uncertainties (Section~\ref{sec:dOH_logU} and Figure~\ref{fig:noise_null}).}
\label{fig:flatmet_U_EBV}
\end{figure*}

Figure~\ref{fig:flatmet_U_EBV} shows $\Delta$(O/H) as a function of $\log U$ for each galaxy. Taken at face value, every galaxy shows a positive correlation: the Pearson coefficient is positive in all 16 galaxies and formally significant ($p<0.05$) in 13 of them, with the strongest relations in NGC~6744, NGC~1566, NGC~2997, and NGC~5236. The Spearman rank coefficient, which we use for the tests below, gives the same result. A positive correlation of this kind was also found for six of these galaxies by \citet{grasha22}. This would suggest that \HII\ regions with a higher ionization parameter lie systematically above their galaxy's metallicity gradient. As we show below, most of this correlation is instead produced by the measurement itself.

Both quantities are derived from the same lines. The \n2o2\ metallicity is derived from the [N\,\textsc{ii}]$\lambda6583$/[O\,\textsc{ii}]$\lambda3727$ ratio, and $\log U$ from the [O\,\textsc{iii}]$\lambda5007$/[O\,\textsc{ii}]$\lambda3727$ ratio together with that same metallicity (Section~\ref{sec:ionization}). A random upward fluctuation in the measured [O\,\textsc{ii}] flux therefore lowers both the inferred abundance and the inferred ionization parameter, and a downward fluctuation raises both. Measurement noise alone thus produces a positive correlation between $\Delta$(O/H) and $\log U$, whose strength depends on how the noise compares with the intrinsic region-to-region scatter. In our sample, the scatter in O/H expected from the line-flux uncertainties alone (0.04--0.09~dex) is comparable to the observed scatter in $\Delta$(O/H) (0.04--0.13~dex). We verified that the catalog uncertainties are realistic by comparing neighboring \HII\ regions: the scatter of the differences in $\Delta$(O/H) between nearest neighbors, which places an upper limit on the true measurement noise, matches the noise predicted from the uncertainties (median ratio 1.05 across the sixteen galaxies, range 0.74--1.66).

To quantify this effect, we construct a forward model in which, by design, there is no physical link between the local metallicity and the ionization parameter. For each galaxy, we assign each \HII\ region an ionization parameter drawn from the galaxy's observed $\log U$ distribution independently of its $\Delta$(O/H), and a metallicity equal to the radial gradient plus its observed $\Delta$(O/H). We then predict its O32 and [N\,\textsc{ii}]/[O\,\textsc{ii}] ratios from the \citet{kewley02} relations, keeping the observed [O\,\textsc{ii}], H$\beta$, and H$\alpha$ fluxes, perturb every line flux by its measured uncertainty, and re-derive the abundance, $\Delta$(O/H), and $\log U$ exactly as for the data. Without noise, this procedure recovers the input values exactly and yields no correlation, so any correlation in the model arises from the measurement uncertainties alone. We repeat this 300 times for each galaxy.

\begin{figure}
\centering
\includegraphics[width=\linewidth]{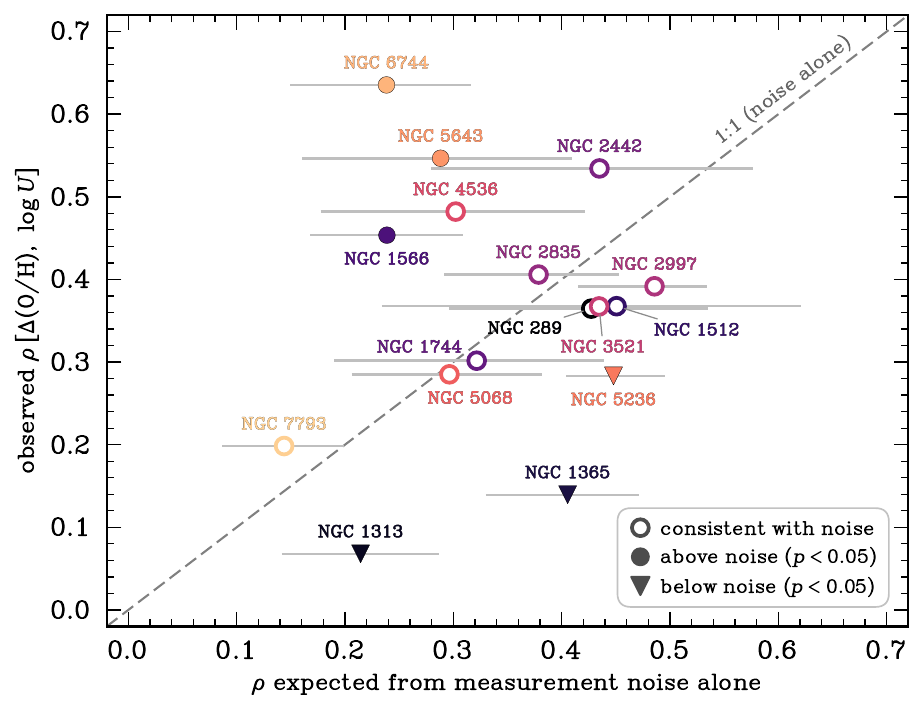}
\caption{Observed Spearman correlation coefficient between $\Delta$(O/H) and $\log U$ for each galaxy (Figure~\ref{fig:flatmet_U_EBV}) against the correlation expected from measurement noise alone, from a forward model with no physical coupling (Section~\ref{sec:dOH_logU}). Horizontal bars show the 16th--84th percentile range of the noise-only expectation over 300 realizations. Galaxies on the dashed one-to-one line have a correlation fully explained by noise. Filled circles and triangles mark the galaxies whose observed correlation is significantly stronger (three) or weaker (three) than the noise-only expectation ($p<0.05$); open circles are consistent with it. }
\label{fig:noise_null}
\end{figure}

Figure~\ref{fig:noise_null} compares the observed Spearman correlation coefficient with the one expected from noise alone. Noise alone produces a median $\rho=0.35$ across the sample, compared with an observed median of $\rho=0.37$, and most galaxies lie close to the one-to-one relation. Three galaxies, NGC~1566, NGC~5643, and NGC~6744, show a correlation significantly stronger than the noise-only expectation ($p<0.05$), with NGC~4536 marginal ($p=0.05$). Three others, NGC~1313, NGC~1365, and NGC~5236, show a correlation significantly weaker than noise alone would produce ($p<0.05$), so the noise-only model also fails for them, in the opposite direction.

A deficit arises if the catalog uncertainties overstate the true noise, so that the model overpredicts the noise-induced correlation, or if a genuine anticorrelation between $\Delta$(O/H) and $\log U$ partly cancels it. The nearest-neighbor test addresses the first possibility. In NGC~1365 and NGC~1313, the nearest-neighbor differences show that the uncertainties do not overstate the noise (ratios of 1.06 and 1.59), so their deficits point to a weak anticorrelation; in NGC~1365, the disjoint-line test below also shows a deficit. In NGC~5236, the nearest-neighbor scatter is only 0.82 times the predicted noise, so its uncertainties overstate the noise by at least $\sim$20 percent. Reducing them by this factor lowers the noise-only expectation from $\rho=0.45$ to 0.39, which still exceeds the observed $\rho=0.28$ ($p=0.02$), so the overestimated uncertainties account for only part of its deficit.

Two further tests confirm that most of the correlation comes from the shared [O\,\textsc{ii}] line. First, computing $\log U$ at each galaxy's median metallicity, i.e.\ from O32 alone, removes the explicit dependence of $\log U$ on each region's abundance but keeps the shared [O\,\textsc{ii}] line; the correlation then remains significant in only 4 of the 16 galaxies (NGC~1566, NGC~2997, NGC~5643, and NGC~6744). Second, we repeat the test with diagnostics that share no emission line: the \citet{dopita16} N2S2H$\alpha$ metallicity, which uses only [N\,\textsc{ii}], [S\,\textsc{ii}], and H$\alpha$, against the dereddened O32 ratio. Because measurement noise cannot correlate these two quantities, the relevant baseline is the correlation expected with no physical coupling, which is slightly negative because O32 decreases with metallicity at fixed $U$ in the photoionization models (median $\rho=-0.14$, including the measurement noise). The observed correlations are close to this expectation (median $\rho=-0.13$), with a significant excess in 5 of the 16 galaxies (NGC~1566, NGC~5068, NGC~5236, NGC~6744, and NGC~7793) and a deficit in NGC~1365 and NGC~1512. NGC~1566 and NGC~6744 are the only galaxies significant in both the noise-only and the disjoint-line tests.

The sign of the relation also depends on the metallicity calibration. Calibrations that include [O\,\textsc{iii}] in the abundance diagnostic, such as O3N2 \citep{pettini04, marino13} or [O\,\textsc{iii}]/[O\,\textsc{ii}]-based calibrations \citep{maiolino08}, instead produce a strong anticorrelation with $\log U$ in our sample, as expected from their construction: an increase in [O\,\textsc{iii}] raises the inferred ionization parameter and lowers the inferred abundance (Appendix~\ref{sec:appendix_calibrator}). The sign and strength of a metallicity--ionization correlation recovered from strong lines therefore depend as much on which lines the two diagnostics share as on the physical conditions in the \HII\ regions. We conclude that most of the apparent coupling in Figure~\ref{fig:flatmet_U_EBV} is a consequence of correlated measurement uncertainties, and that a physical coupling beyond this is detected robustly in only a few galaxies.

\subsection{Azimuthal Structure}\label{sec:azimuthal}
We next test for coherent \emph{azimuthal} (non-axisymmetric) structure in $\Delta$(O/H) and $\log U$, independent of any radial trend.

To do this, we deproject each \HII\ region's sky position into a galactocentric radius and azimuthal angle $\phi$, using the inclination and position angle of Table~\ref{tab:1} and a coordinate center chosen so that the recomputed radii match those used throughout the paper. For each galaxy, we fit $\Delta$(O/H) and $\log U$ with the harmonic model
\begin{equation}
Y(\phi) = a_0 + a_1\cos\phi + b_1\sin\phi + a_2\cos2\phi + b_2\sin2\phi
\end{equation}
by OLS. Because $\phi=0$ is set by the sky coordinate grid rather than by any feature of the galaxy, only complete cosine and sine pairs are independent of that arbitrary origin, so we consider three models: no azimuthal dependence, the $m=1$ (lopsided) pair alone, and the full $m=1+m=2$ (lopsided plus two-armed) model. The full model has five free parameters, a substantial number for our smallest samples (22 \HII\ regions in NGC~1512 and 33 in NGC~2442), and in-sample $R^2$ can only increase as parameters are added. We therefore select among the three models with the Bayesian Information Criterion (BIC), which penalizes additional parameters, and validate the selected model with its leave-one-out (loo) cross-validated $R^2$, $R^2_{\rm loo}$, computed analytically from the OLS leverages, which decreases, and can fall below zero, once a model fits noise rather than structure. Finally, we test the significance of the selected model by randomly permuting the azimuthal angles of the \HII\ regions 2000 times, refitting the same model, and computing the fraction of permutations whose $R^2$ equals or exceeds the observed value. The permutation test refits only the selected model, so its $p$-values do not include the model-selection step and should be read as approximate.

\begin{figure*}
\centering
\includegraphics[width=\textwidth]{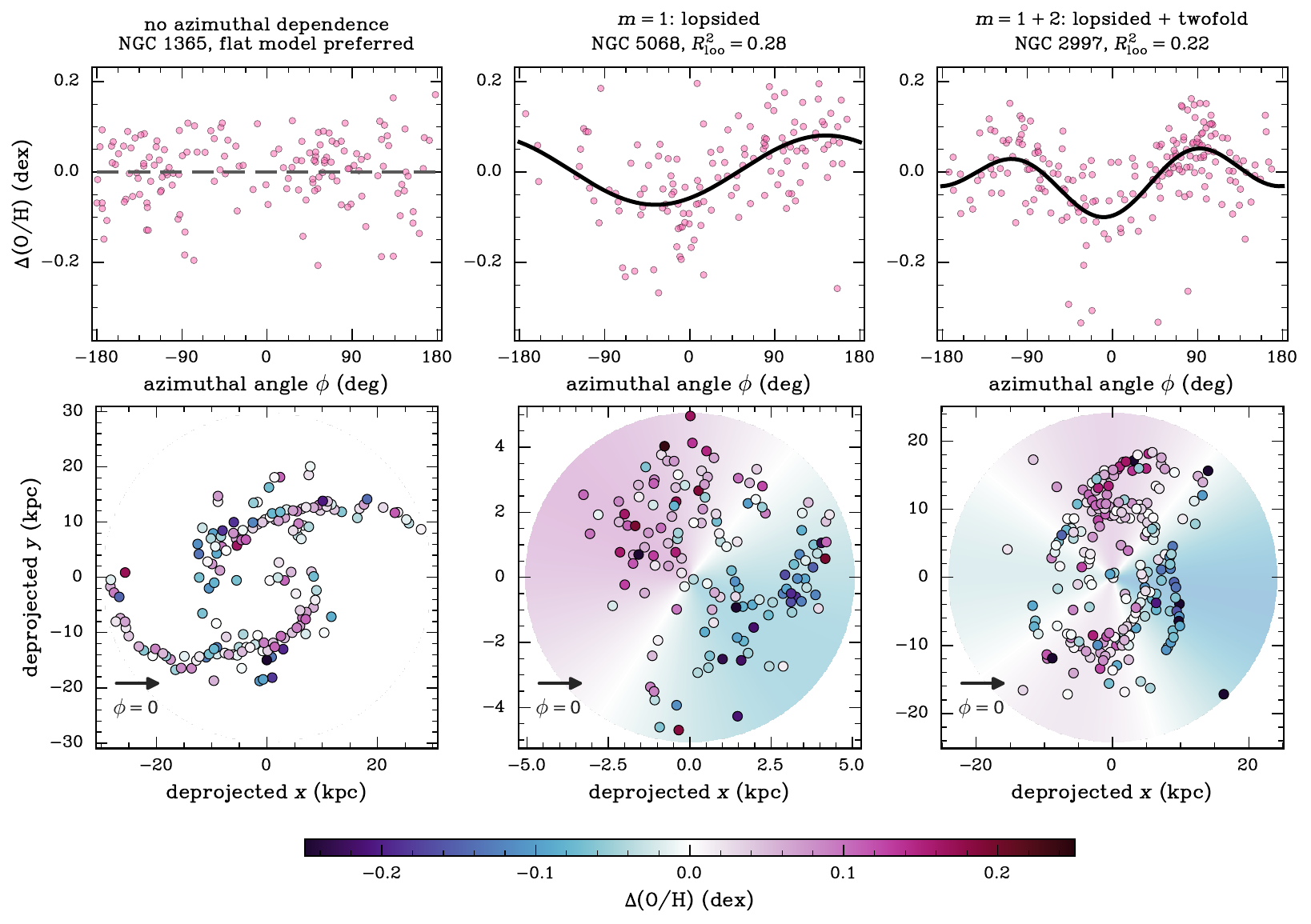}
\caption{The three azimuthal models used in this section, shown for three galaxies. \emph{Top:} $\Delta$(O/H) against azimuthal angle $\phi$, with the model selected by BIC (a flat dashed line where no azimuthal dependence is preferred). \emph{Bottom:} the same \HII\ regions on the deprojected, face-on disk, with points colored by $\Delta$(O/H). The background color shows the BIC-selected model on the same color scale, painted as a function of $\phi$ only, so that it does not depend on radius (it is uniform where no azimuthal dependence is preferred). The arrow marks $\phi=0$, an arbitrary reference direction. NGC~1365 (left) has spiral arms, but its $\Delta$(O/H) does not vary coherently with azimuth. NGC~5068 (middle) is lopsided, with one side of the disk more metal-rich than the other. NGC~2997 (right) also shows a two-fold pattern.}
\label{fig:azimuthal_schematic}
\end{figure*}

It helps to picture the model on the deprojected disk (Figure~\ref{fig:azimuthal_schematic}). Each \HII\ region is assigned a value that depends only on its azimuth $\phi$ and not on its radius, as if the disk were cut into angular slices. The $m=1$ model describes a lopsided disk, with one side of the galaxy more metal-rich than the opposite side. Adding $m=2$ allows two opposite sides to be enriched relative to the two sides between them. The direction of the maximum is a free parameter for each galaxy and is not tied to a bar or spiral arm, which is why only cosine and sine pairs are used. Because the model does not depend on radius, it does not describe a winding spiral: the azimuth of a spiral arm changes with radius, so over a wide radial range its signal is spread over all angles. The test is therefore most sensitive to structure that keeps a fixed orientation across the disk, such as lopsidedness, and a null result does not rule out structure that follows the spiral arms.

\begin{figure*}
\centering
\includegraphics[width=\textwidth]{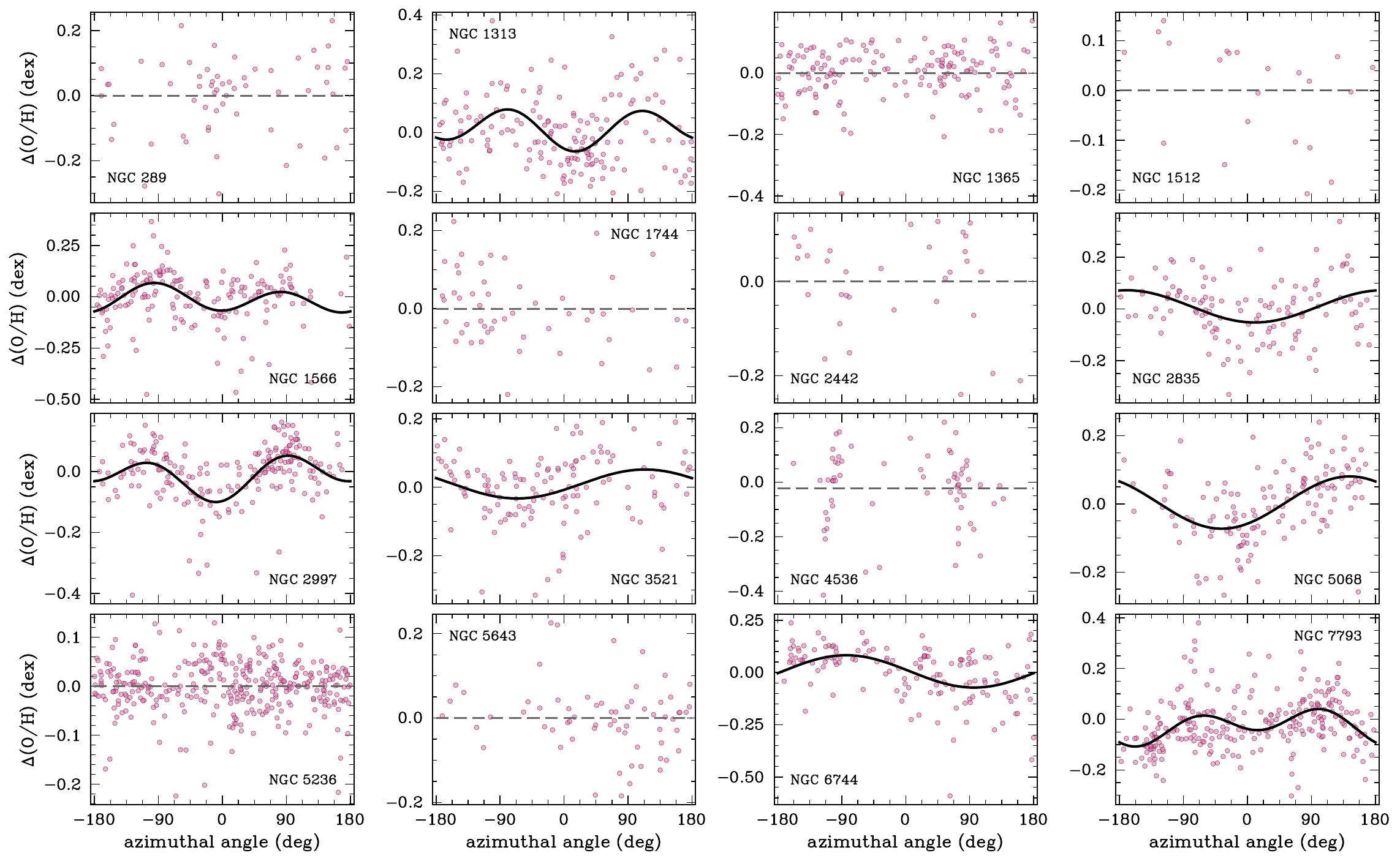}
\caption{
Azimuthal distribution of the residual metallicity $\Delta$(O/H) (after removal of each galaxy's radial gradient, Section~\ref{sec:delOH}) as a function of deprojected azimuthal angle $\phi$, for each galaxy in the sample. The curve shows the BIC-selected harmonic model (Figure~\ref{fig:azimuthal_schematic}): a flat dashed line where no azimuthal dependence is preferred, otherwise the best-fit $m=1$ or $m=1+m=2$ model. The selected model, its $R^2$, and its permutation-test significance for every galaxy are listed in Table~\ref{tab:azimuthal_robustness}; coherent azimuthal structure is recovered in 8 of the 16 galaxies.
}
\label{fig:azimuthal_dOH}
\end{figure*}

\begin{figure*}
\centering
\includegraphics[width=\textwidth]{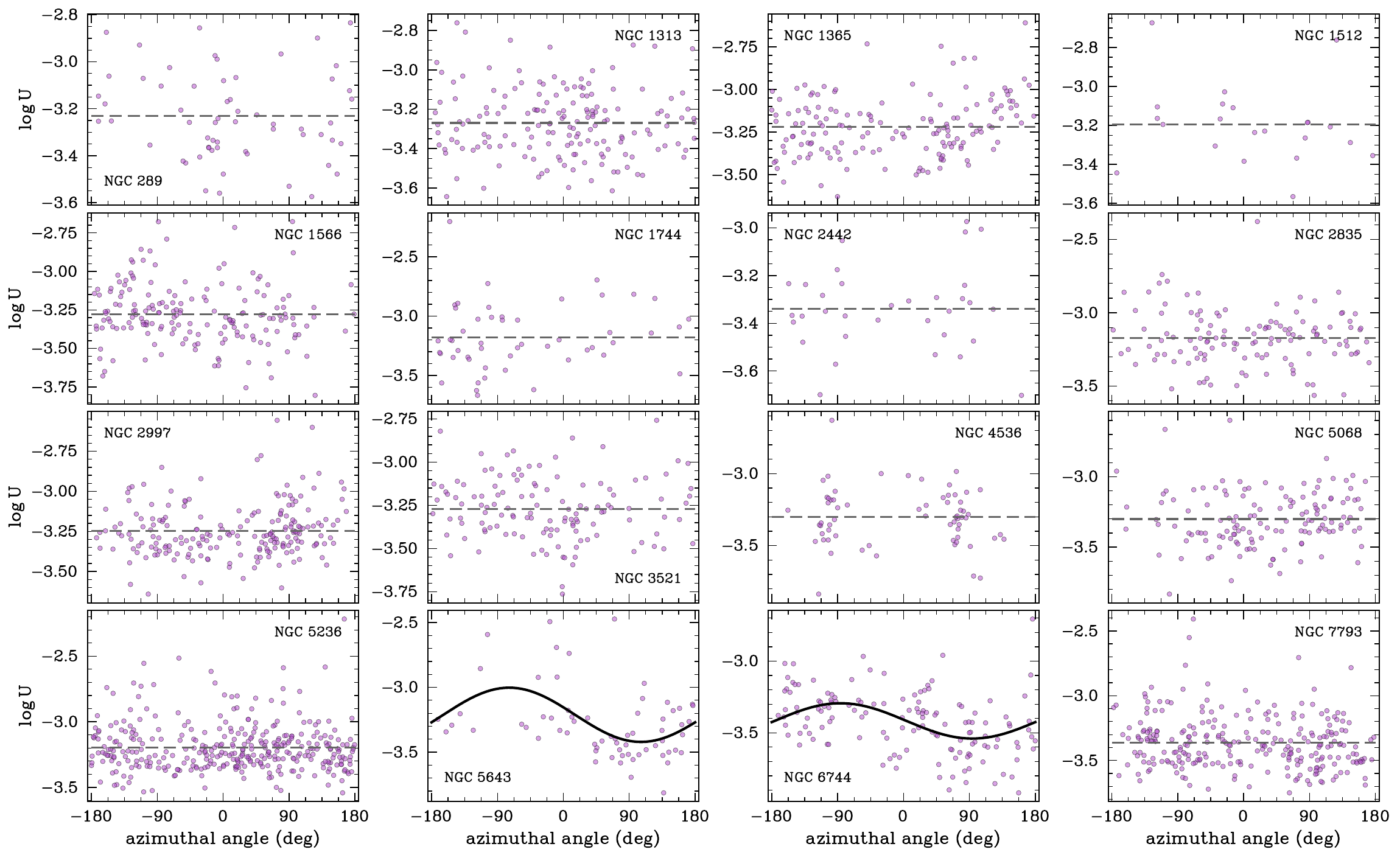}
\caption{
As Figure~\ref{fig:azimuthal_dOH}, but for the ionization parameter $\log U$ (Table~\ref{tab:azimuthal_robustness}). Significant azimuthal structure is recovered in only 2 of the 16 galaxies, NGC~5643 and NGC~6744; for every other galaxy, BIC prefers no azimuthal dependence at all.
}
\label{fig:azimuthal_logU}
\end{figure*}

Figures~\ref{fig:azimuthal_dOH} and \ref{fig:azimuthal_logU} show the azimuthal distribution of $\Delta$(O/H) and $\log U$, respectively, for each galaxy, together with the BIC-selected model (a flat line at the mean where no azimuthal dependence is preferred). We recover statistically significant ($p<0.05$) azimuthal structure in $\Delta$(O/H) for 8 of the 16 galaxies, most strongly in NGC~5068 and NGC~2997 ($R^2_{\rm loo}=0.28$ and $0.22$, respectively; Table~\ref{tab:azimuthal_robustness}), with the remaining six significant galaxies (NGC~1313, NGC~1566, NGC~2835, NGC~3521, NGC~6744, and NGC~7793) showing more modest structure ($R^2_{\rm loo}=0.04$--$0.14$). The $m=1$ (lopsided) term alone is preferred in four of the eight and the full $m=1+m=2$ model in the other four. In $\log U$, only 2 of the 16 galaxies (NGC~5643 and NGC~6744) show significant structure once model complexity is accounted for; every other galaxy's azimuthal $\log U$ variation is consistent with pure scatter around the mean. Where significant, the harmonic fits explain only a modest fraction of the scatter, so azimuthal structure is a secondary contributor superposed on the dominant radial trends. Unlike a correlation between two quantities derived from the same emission lines (Section~\ref{sec:dOH_logU}), this result is not produced by measurement noise: the noise in individual \HII\ regions is not coherent in azimuth, so it can only dilute a real signal. Systematic effects could still contribute, such as uneven coverage in radius and azimuth combined with departures of the radial profile from a straight line (as in the outer disk of NGC~1566), or errors in the adopted inclination, position angle, or center. Face-on views of the fitted models are shown in Appendix~\ref{sec:appendix_faceon}.

The validation confirms these detections (Table~\ref{tab:azimuthal_robustness}). For $\Delta$(O/H), BIC prefers some azimuthal dependence in 8 of the 16 galaxies, and every one of these has $R^2_{\rm loo}>0$, so the selected model predicts held-out \HII\ regions better than the galaxy's mean. For $\log U$, BIC prefers no azimuthal dependence in 14 of the 16 galaxies, and only NGC~5643 and NGC~6744 have both a preferred harmonic model and $R^2_{\rm loo}>0$, a much smaller fraction than a fixed five-parameter model and a permutation test alone would suggest.

\begin{table}
\footnotesize
\setlength{\tabcolsep}{3pt}
\caption{BIC-selected harmonic model order, leave-one-out cross-validated $R^2$ ($R^2_{\rm loo}$), and permutation-test $p$-value for $\Delta$(O/H) and $\log U$, for each galaxy. ``None'' indicates BIC prefers no azimuthal dependence, in which case no permutation test is performed; $R^2_{\rm loo}>0$ indicates the selected model genuinely improves out-of-sample prediction relative to the galaxy's mean.}
\label{tab:azimuthal_robustness}
\begin{tabular}{lcccc}
\hline
& & \multicolumn{2}{c}{$\Delta$(O/H)} & \multicolumn{1}{c}{$\log U$} \\
Galaxy & $N_{\rm HII}$ & model, $R^2_{\rm loo}$ & $p$ & model, $R^2_{\rm loo}$, $p$ \\
\hline
NGC~289 & 60  & None & -- & None \\
NGC~1313 & 163 & $m=1{+}2$, $0.09$ & $<5\times10^{-4}$ & None \\
NGC~1365 & 154 & None & -- & None \\
NGC~1512 & 22  & None & -- & None \\
NGC~1566 & 173 & $m=1{+}2$, $0.07$ & $<5\times10^{-4}$ & None \\
NGC~1744 & 51  & None & -- & None \\
NGC~2442 & 33  & None & -- & None \\
NGC~2835 & 123 & $m=1$, $0.09$ & $<5\times10^{-4}$ & None \\
NGC~2997 & 203 & $m=1{+}2$, $0.22$ & $<5\times10^{-4}$ & None \\
NGC~3521 & 127 & $m=1$, $0.04$ & $0.008$ & None \\
NGC~4536 & 65  & None & -- & None \\
NGC~5068 & 135 & $m=1$, $0.28$ & $<5\times10^{-4}$ & None \\
NGC~5236 & 348 & None & -- & None \\
NGC~5643 & 65  & None & -- & $m=1$, $0.15$, $<5\times10^{-4}$ \\
NGC~6744 & 139 & $m=1$, $0.14$ & $<5\times10^{-4}$ & $m=1$, $0.13$, $<5\times10^{-4}$ \\
NGC~7793 & 265 & $m=1{+}2$, $0.13$ & $<5\times10^{-4}$ & None \\
\hline
\end{tabular}
\end{table}

\section{Discussion}\label{sec:discussion}

\subsection{What the \HII\ Region Population Tells Us About the Catalog}\label{sec:discussion_population}
The \HII\ region luminosity functions and size--luminosity relations show that the catalog recovers a realistic population, and they also show its main limitation. The luminosity-function slopes match those of PHANGS--MUSE \citep{santoro22} even though our regions are identified at about 30--170~pc per spaxel, but the region sizes track that resolution almost exactly (Section~\ref{sec:population}), and the luminosity--size slopes fall between the constant surface brightness and constant density limits rather than at the constant density value found at $\sim$45~pc by \citet{zurita26}. The sizes and the shallow luminosity--size slopes point to the same picture: in the more distant galaxies, many of our regions are likely blends of several \HII\ regions and the diffuse gas between them. Every quantity we derive for a region is therefore a luminosity-weighted mean over that blend. This matters most for relations measured between regions, such as the metallicity--ionization correlation discussed below, and less for the radial and azimuthal trends, which are set by how the mean properties of regions vary across the disk.

\subsection{Radial Gradients and Interaction History}\label{sec:discussion_comparison}
Normalized to the disk size, the three flattest metallicity gradients belong to NGC~2442 ($-0.01\pm0.06$~dex~$R_{25}^{-1}$), NGC~1313 ($-0.08\pm0.04$~dex~$R_{25}^{-1}$), and NGC~5236 ($-0.11\pm0.02$~dex~$R_{25}^{-1}$), compared with $-0.19$ to $-0.67$~dex~$R_{25}^{-1}$ for the other thirteen galaxies (Table~\ref{tab:gradients_hii}), and all three show evidence of past interactions. NGC~2442 has a tidally distorted, asymmetric disk and a disturbed velocity field from a close encounter with a companion \citep{mihos97, pancoast10}, and an associated intergalactic H\,\textsc{i} cloud that was likely torn loose in the encounter \citep{ryder01}. NGC~1313 has an H\,\textsc{i} loop attributed to a tidal interaction with a disrupted satellite galaxy \citep{peters94}, and a flat abundance gradient has been found independently, possibly a result of a past minor merger \citep{ojeda-diaz26}. NGC~5236 hosts a stellar stream \citep{malin97} whose imprint on the kinematics of the outer H\,\textsc{i} disk marks it as the remnant of an object that interacted with the galaxy \citep{heald16}, and anomalous-velocity H\,\textsc{i} clouds attributed in part to tidal effects \citep{miller09}. Interacting galaxies have systematically flatter gradients than isolated ones, because interaction-driven inflows carry metal-poor gas from the outer disk inwards \citep{rupke10, kewley10, torrey12}, so these flat gradients may record the galaxies' interaction histories. NGC~1313 is, however, also the lowest-mass galaxy in the sample ($\log M_\star=9.26$), and low-mass galaxies have flatter gradients regardless of environment \citep{belfiore17}. The flat or rising centers of NGC~1566 and NGC~3521 (Table~\ref{tab:inner_gradients}) could reflect bar-driven inflows, nuclear activity, or late-stage mergers.

\subsection{The Residual Metallicity--Ionization Correlation}\label{sec:discussion_1}\label{sec:discussion_jiyan}
The positive $\Delta$(O/H)--$\log U$ correlation found in every galaxy is, for most of the sample, produced by the measurement itself (Section~\ref{sec:dOH_logU}). This is not specific to TYPHOON: any analysis that derives the metallicity and the ionization parameter from line ratios that share an emission line will find a correlation whose sign and strength reflect the shared lines (Appendix~\ref{sec:appendix_calibrator}), and standard significance tests will report it as highly significant because they test against zero rather than against the noise-induced baseline. Bootstrap resampling of regions does not remove the correlation, because each region carries its correlated errors with it. Correlations measured from these diagnostics in earlier work, including \citet{grasha22}, should be read in this light. A coupling beyond the noise survives both of our tests only in NGC~1566 and NGC~6744, while NGC~1365 shows a correlation weaker than noise alone produces in both tests, pointing to a weak anticorrelation.

These results bear on two conflicting pictures from earlier work. \citet{ji22} find, using $\sim$1.65 million MaNGA \HII-region spaxels, that the recovered metallicity--ionization relation depends strongly on the photoionization model and line ratios used, with their best-fitting model giving a positive correlation. \citet{garner25} find instead an anticorrelation, $U\propto Z^{-0.5}$ to $Z^{-0.67}$, for 1532 \HII\ regions in NGC~628 resolved at $\sim$35~pc, as predicted for wind-driven bubbles \citep{dopita06}, and attribute earlier non-detections of this anticorrelation, including that of \citet{grasha22}, to the blending of regions at coarser resolution. Our results add a more general cause, shared emission lines, which, for our diagnostics, produces a positive correlation at any resolution. Where the two quantities share no lines, we find at most a modest positive excess in 5 of the 16 galaxies, and a weak anticorrelation in NGC~1365, so the sign of a genuine local coupling remains open. On the scale of individual giant \HII\ regions, abundance-sensitive line ratios are nearly uniform while the ionization varies strongly \citep{garner26}, also suggesting that variations in ionization are not accompanied by variations in abundance. A definitive test needs the two quantities measured from disjoint lines, or all line fluxes modeled jointly with their covariance \citep[as in][]{ji22}, and compared against a noise expectation rather than zero.

\subsection{Azimuthal Structure and ISM Mixing}\label{sec:discussion_mixing}
A radial gradient alone cannot tell us whether the gas at a given radius is well mixed. In 8 of the 16 galaxies it is not fully mixed: $\Delta$(O/H) shows coherent non-axisymmetric structure (Section~\ref{sec:azimuthal}), a modest contribution to the region-to-region scatter ($R^2_{\rm loo}\sim0.04$--$0.28$) superposed on the dominant radial trend. Unlike the metallicity--ionization correlation, this is not produced by measurement noise, and it is only measurable because TYPHOON covers the full circumference of each disk rather than isolated azimuthal wedges. If freshly produced metals were mixed around the disk on a timescale short compared with the time between successive passages of a spiral arm or other perturbation \citep{roy95, krumholz18}, no such structure would survive.

The interacting galaxies suggest that radial and azimuthal mixing are separate questions. Of the three galaxies with the flattest radial gradients, NGC~1313 has significant azimuthal structure ($R^2_{\rm loo}=0.09$), while NGC~2442 and NGC~5236 have none. An interaction can therefore flatten the radial gradient without erasing azimuthal variations, although simulations predict that mergers and flybys can disrupt azimuthal age and chemical patterns \citep{chen26}, and three galaxies cannot tell us which outcome is typical.

The galaxy-to-galaxy diversity in azimuthal structure resembles the diversity in the arm/interarm offsets measured by \citet{chen24a} for nine of these galaxies. They find an offset between the two sides of the arms in only a few: NGC~1365 and NGC~1566 have higher metallicity on the trailing side, NGC~2442 shows the opposite sign, which they attribute to an ongoing merger, and the other six show no offset; a similar variation is seen at $z\sim0.3$ \citep{chen24}. For NGC~1365, our whole-disk test finds no significant structure, whereas \citet{ho17} report an azimuthal signal over a restricted radial range, measured relative to a fitted spiral. The two tests address different questions, since ours looks for structure at a fixed azimuth across radii. Appendix~\ref{sec:appendix_ngc1365} shows that the marginal signal we recover in their radial range falls to near zero under cross-validation, and that the only cross-validated structure in NGC~1365 is concentrated at about $0.35$--$0.45\,R_{25}$ (11--14~kpc), although no single radial window is significant once the number of windows tried is accounted for. If real, such a localized signal could reflect a distinct history of that part of the disk, which chemical archaeology could test \citep{kewley26}.

The azimuthal patterns in metallicity and ionization are largely independent: only NGC~6744 shows significant structure in both, the other seven galaxies with azimuthal $\Delta$(O/H) show none in $\log U$, and the $\log U$ structure of NGC~5643 has no counterpart in $\Delta$(O/H). One plausible reading of the rarity of azimuthal $\log U$ structure is that metallicity is a cumulative tracer: an enrichment asymmetry, for example one imprinted by the passage of a spiral arm, can persist in the gas long after the arm has moved on. The ionization parameter is set by the massive stars ionizing each region today, so a coherent azimuthal $\log U$ pattern requires star formation itself to be organized in azimuthal phase by a persistent spiral pattern, as \citet{chen24a} find in only a minority of these galaxies. The gas-phase metallicity may therefore preserve a record of where metals were produced, while the ionization does not. If so, metals at a given radius mix around the disk more slowly than the time between successive arm passages. We do not measure this timescale here, and the lopsided ($m=1$) patterns need not be tied to arm passage; we will test both in a forthcoming paper (K. Grasha et al., in preparation).

\section{Summary and Conclusions}\label{sec:conclusion}
We present a catalog of 2126 \HII\ regions across the full star-forming disks of sixteen nearby spiral galaxies observed by the TYPHOON Program, with their metallicities, ionization parameters, ISM pressures, electron densities, extinctions, sizes, and H$\alpha$ luminosities. The catalog is publicly available (see Data Availability). Our main findings are:

\begin{enumerate}\itemsep4pt

\item The radial metallicity gradients are negative or flat (Figure~\ref{fig:metallicity_gradient}). The three flattest, in NGC~2442, NGC~1313, and NGC~5236, belong to galaxies with evidence of past interactions, consistent with interaction-driven inflows flattening the gradient, although NGC~1313 is also the lowest-mass galaxy in the sample. The inner disks are diverse: NGC~1566 and NGC~3521 are flat or rising within 6~kpc, while NGC~2835 and NGC~289 are steeper there than across the full disk (Table~\ref{tab:inner_gradients}).

\item The ionization parameter varies little with radius, with gradients no larger than 0.23~dex~$R_{25}^{-1}$ in magnitude in 15 of the 16 galaxies, the exception being NGC~6744 at $+0.43$ (Figure~\ref{fig:ionization_gradient}). Within each galaxy, it also correlates positively with the residual metallicity, but this correlation is mostly produced by the measurement: [O\,\textsc{ii}]$\lambda3727$ enters both quantities, and its noise alone produces a median correlation of $\rho=0.35$, compared with $\rho=0.37$ observed (Figure~\ref{fig:noise_null}). Only 3 of the 16 galaxies show a significantly stronger correlation, and only NGC~1566 and NGC~6744 remain significant when the two quantities are measured from lines they do not share. Metallicity--ionization relations built from shared emission lines need to be tested against their noise before they are interpreted physically.

\item A test that fits azimuth alone, with no assumption about spiral-arm geometry and with the model chosen and validated by cross-validation and permutation, finds that the residual metallicity varies coherently around the disk, at a fixed radius, in half of the galaxies (8 of 16), whereas the ionization parameter does so in only two (Figures~\ref{fig:azimuthal_dOH} and \ref{fig:azimuthal_logU}). The azimuthal structure is modest and is not produced by measurement noise. Because the test is sensitive to structure with a fixed orientation, such as lopsidedness, it does not rule out structure that follows the spiral arms. Metallicity records past enrichment, while the ionization parameter reflects only the massive stars ionizing each region today, so this suggests that the gas at a given radius is not fully mixed around the disk.

\item The \HII\ region H$\alpha$ luminosity functions have a mean slope of $\langle\alpha\rangle=1.71\pm0.26$ ($1.89\pm0.06$ for all regions together), in close agreement with the $1.73\pm0.15$ found for PHANGS--MUSE galaxies \citep{santoro22} (Figure~\ref{fig:lumfunc}). Within each galaxy, H$\alpha$ luminosity scales with region radius with slopes between those expected for constant H$\alpha$ surface brightness (2) and constant rms electron density (3), a mean slope of $2.71\pm0.05$, and no dependence on physical resolution (Figure~\ref{fig:Halpha_lum}). Region sizes closely track the physical resolution, so many regions, particularly in the more distant galaxies, are likely blends of several \HII\ regions, and their abundances and ionization parameters are luminosity-weighted means.

\end{enumerate}

Together, these results show that a radial gradient does not capture the full chemical structure of a disk: metals are not perfectly mixed around each radius, and the ionization parameter, which tracks only current star formation, does not trace that structure. The catalog extends such tests from the inner regions to the full star-forming disks, where gas inflows and interactions are expected to leave their mark. Three follow-ups would sharpen them. An arm/interarm classification from an independent spiral-arm mask would show whether the azimuthal metallicity structure is tied to spiral-arm passage. An ionization diagnostic that shares no lines with the metallicity diagnostic, such as [S\,\textsc{iii}] with MUSE or the Local Volume Mapper, would test the local metallicity--ionization coupling directly. Finally, matching the radial metallicity profiles to IllustrisTNG galaxies, as \citet{kewley26} did for NGC~1365, would connect the flat and inner-disk gradients to each galaxy's assembly history.

\section*{Data Availability}
The \HII\ region catalogs for the TYPHOON spiral galaxies are available on Zenodo at \url{https://doi.org/10.5281/zenodo.23523124}. Other data underlying this article will be shared on reasonable request to the corresponding author.

\section*{Acknowledgements}
We are grateful for the enlightening discussions and valuable comments on this work by an anonymous referee that improved the scientific outcome and quality of the paper.

This paper is based on spectrophotometric data cubes obtained with the du~Pont 2.5m Telescope at the Las~Campanas Observatory, in Chile, as part of the TYPHOON Program, which has been obtaining optical data cubes for the largest angular-sized galaxies in the southern hemisphere. TYPHOON PI, B.F. Madore, and his many participating team members thank past Directors of the Carnegie Observatories (Drs. Wendy L. Freedman and John Mulchaey) and the numerous time assignment committees for their generous and long-term support of this program.
This research was conducted on Ngunnawal Indigenous land.
K.G. and this project are supported by the Australian Research Council through the Discovery Programme (project number DP240101472) and the Discovery Early Career Researcher Award (DECRA) Fellowship DE220100766, both funded by the Australian Government.

This research has made use of the NASA/IPAC Extragalactic Database (NED) which is operated by the Jet Propulsion Laboratory, California Institute of Technology, under contract with NASA.
This research also made use of NASA's Astrophysics Data System Bibliographic Services.
This research made use of Astropy (\url{http://www.astropy.org}), a community-developed core Python package for Astronomy \citep{astropy13, astropy18}.
Parts of the results in this work make use of the colormaps in the CMasher package \citep{vandervelden20}.
The authors thank the invaluable labour of the maintenance and clerical staff at their respective institutions, whose contributions make scientific discoveries a reality.
Generative AI (Anthropic's Claude, via Claude Code) is used to help debug analysis code, produce figures, and provide surface-editing of the text. Its outputs were validated by reproducing key results with independent scripts and checking all quoted numbers against the analysis outputs. All cited references are checked against their DOI records and are not created from AI. The authors take full responsibility for the content of the paper.

Facility: du Pont 2.5m (WFCCD).

Software:
Astropy \citep{astropy13, astropy18},
CMasher \citep{vandervelden20};
iPython \citep{ipython},
Matplotlib \citep{matplotlib},
Numpy \citep{numpy11, numpy20},
HIIphot \citep{thilker00},
pPXF \citep{cappellari04, cappellari17},
LZIFU \citep{ho16}

\bibliography{library}

\appendix
\section{Galaxy Gallery}\label{sec:appendix_gallery}
\begin{figure*}
\includegraphics[width=\textwidth]{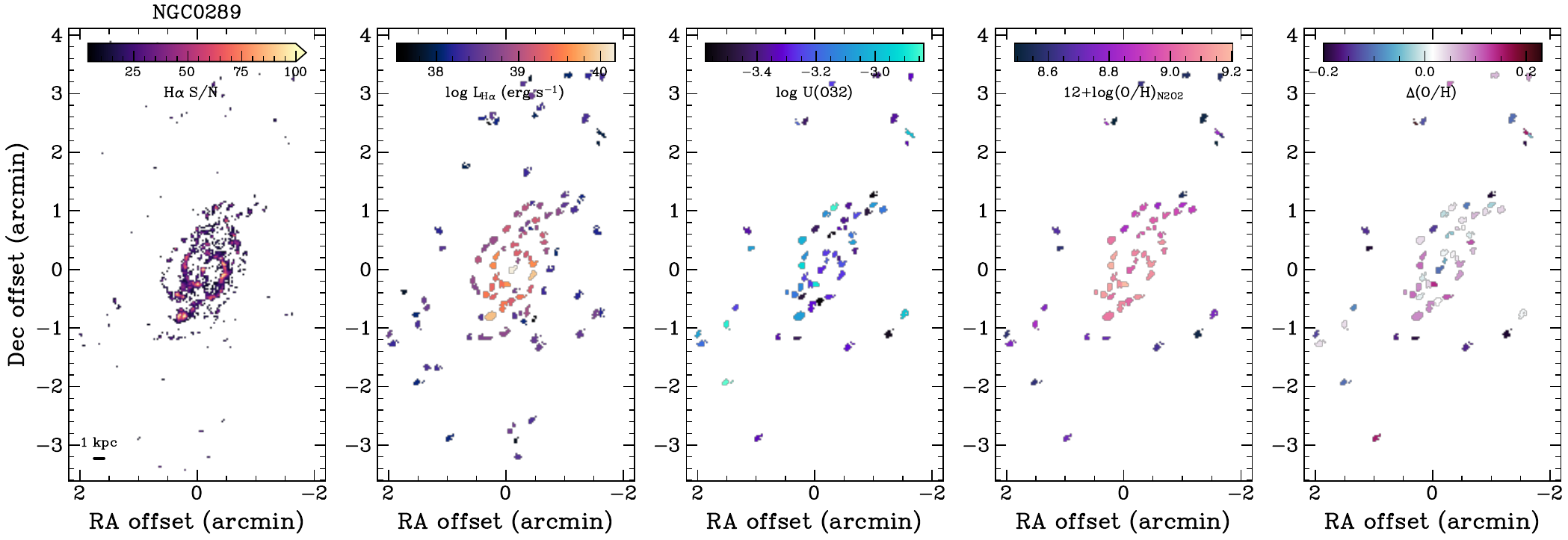}
\includegraphics[width=\textwidth]{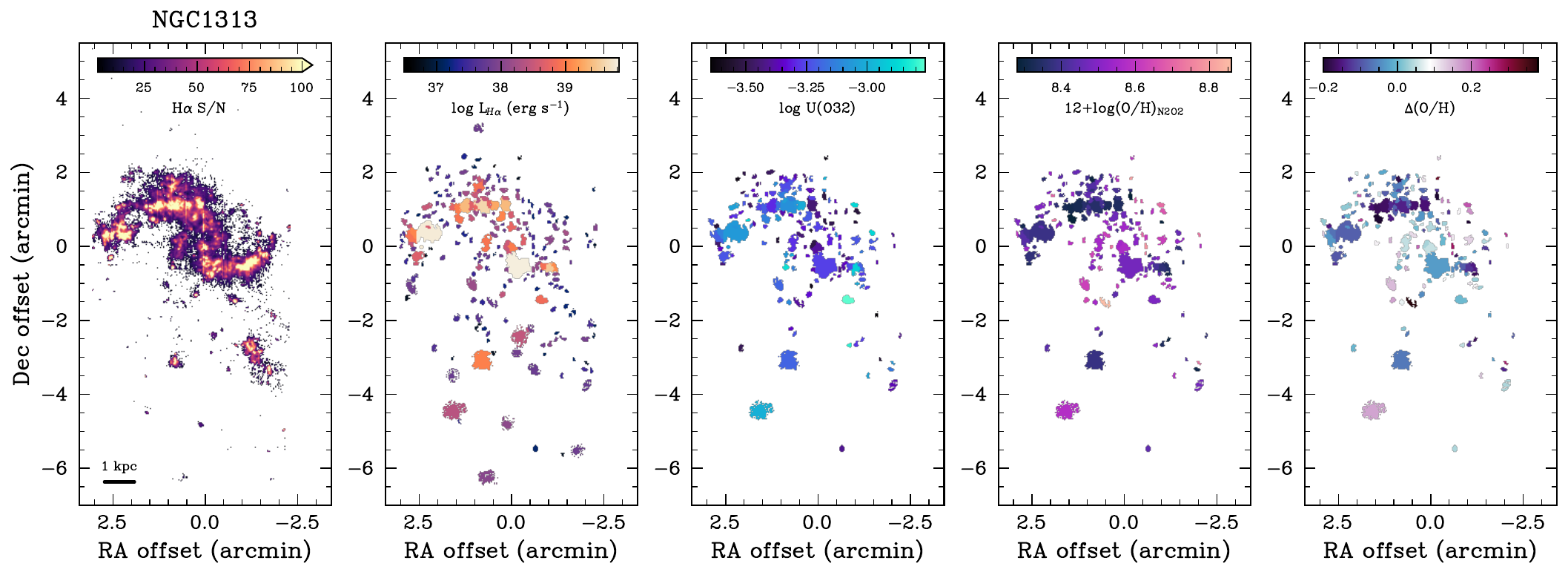}
\includegraphics[width=\textwidth]{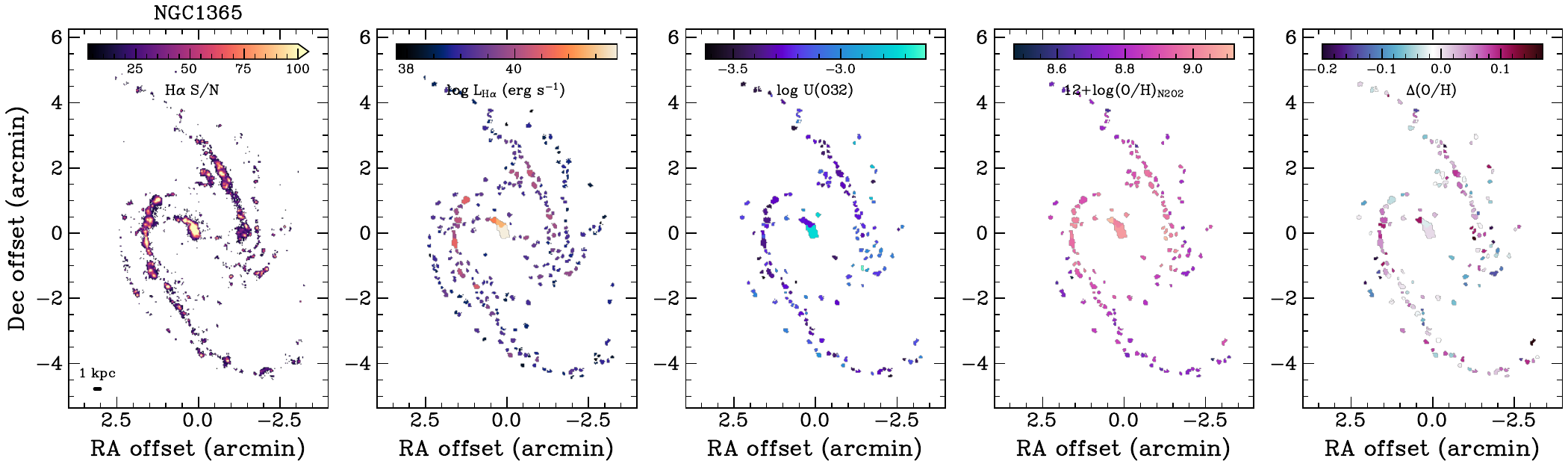}
\includegraphics[width=\textwidth]{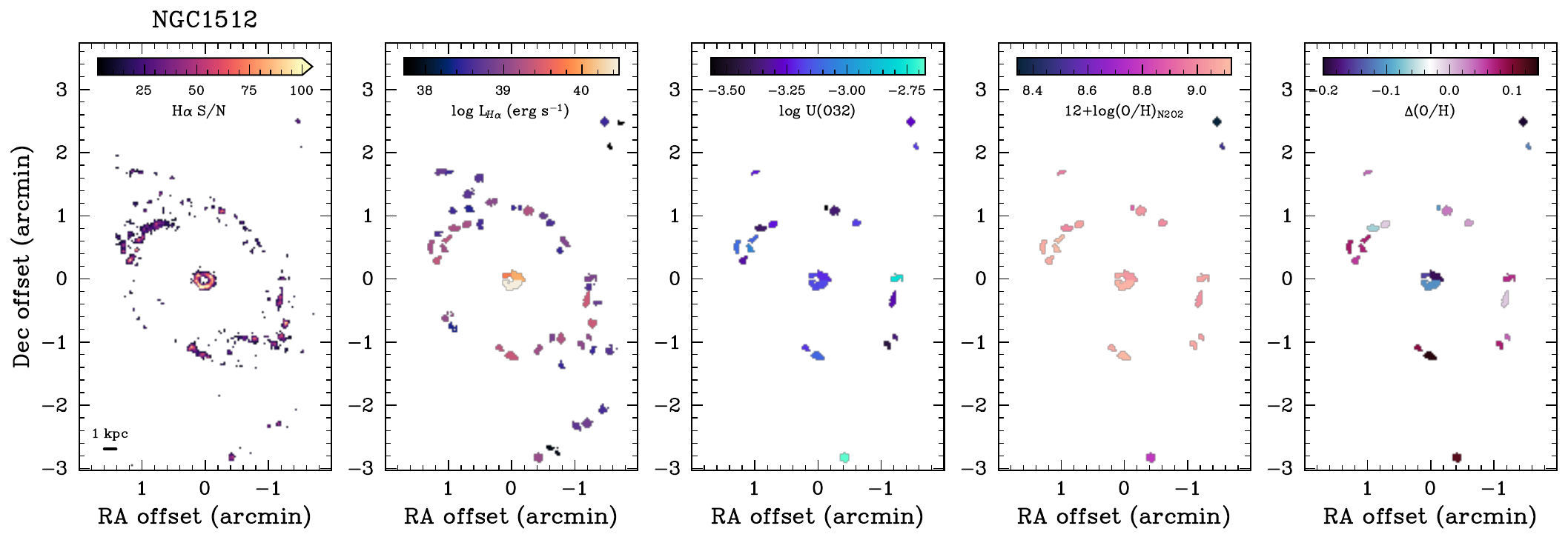}
\caption{Same as Figure~\ref{fig:galaxies}, but for NGC~289, NGC~1313, NGC~1365, and NGC~1512.}
\label{fig:gal_gallery}
\end{figure*}

\begin{figure*}
\includegraphics[width=\textwidth]{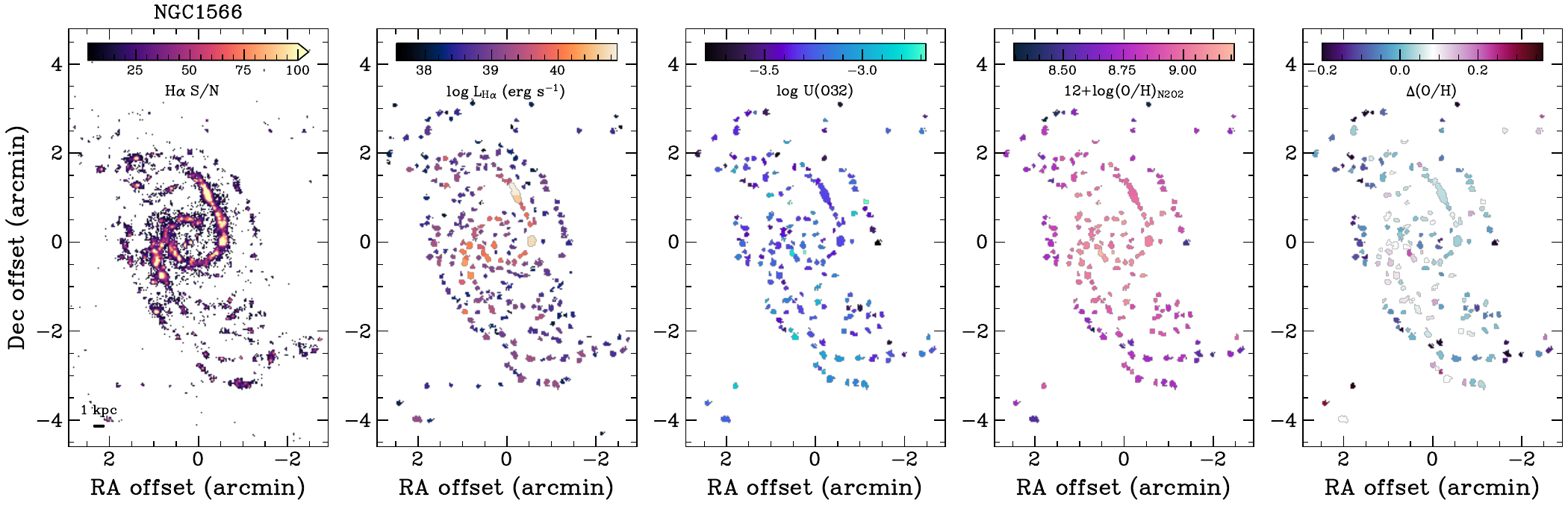}
\includegraphics[width=\textwidth]{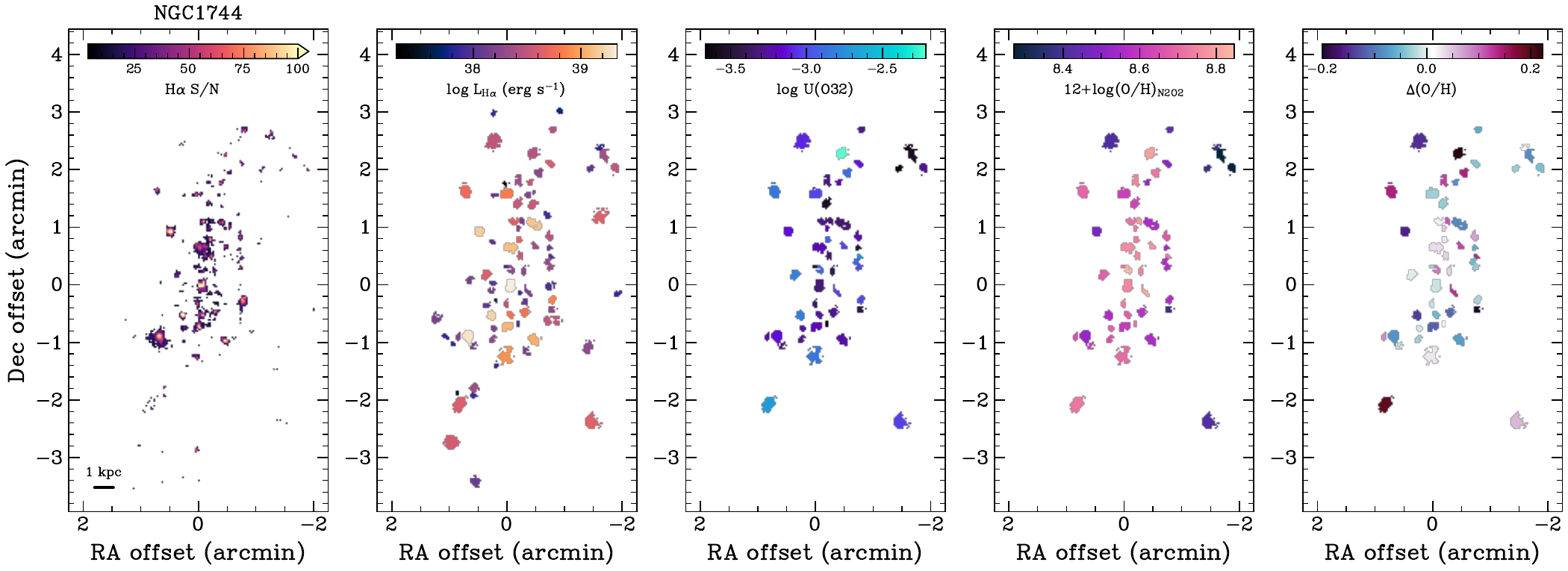}
\includegraphics[width=\textwidth]{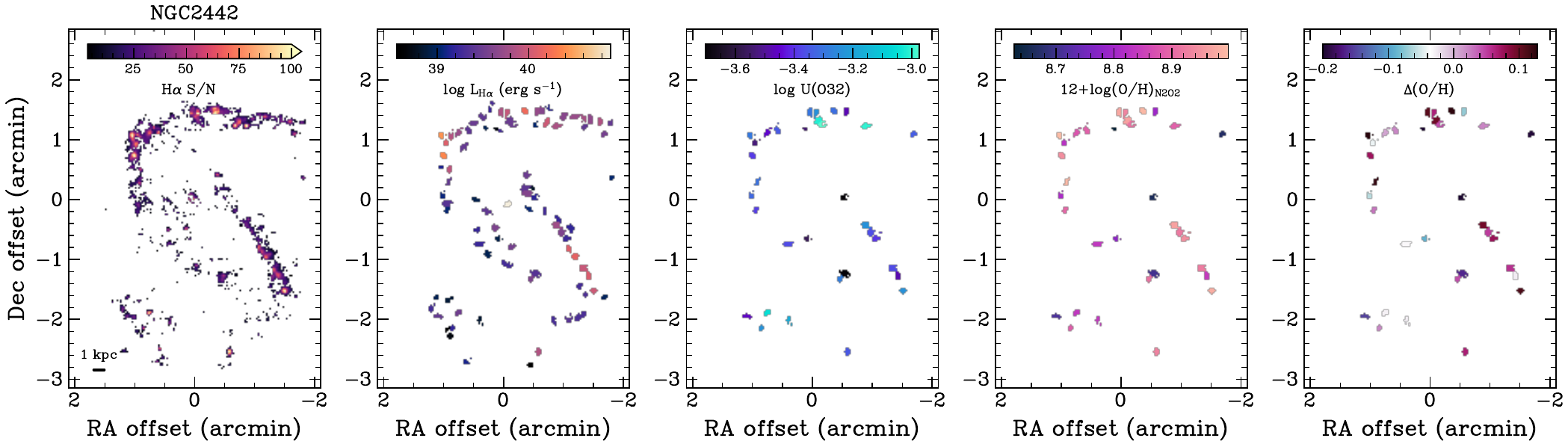}
\includegraphics[width=\textwidth]{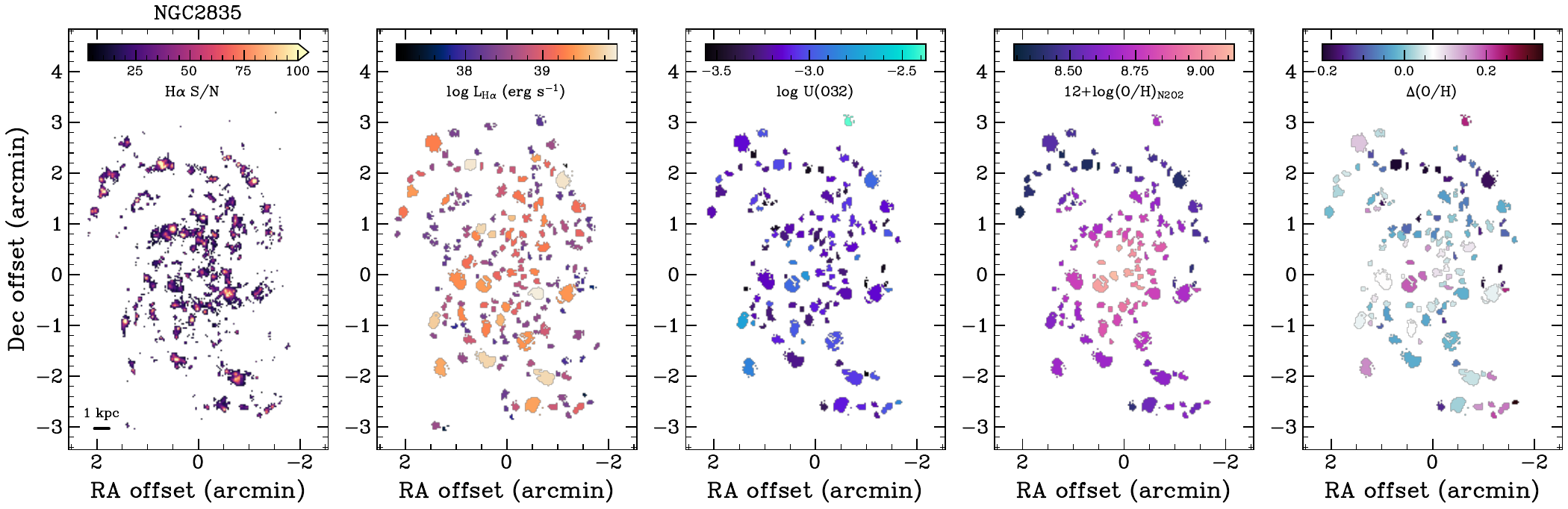}
\caption{Same as Figure~\ref{fig:galaxies}, but for NGC~1566, NGC~1744, NGC~2442, and NGC~2835.}
\label{fig:gal_gallery2}
\end{figure*}

\begin{figure*}
\includegraphics[width=\textwidth]{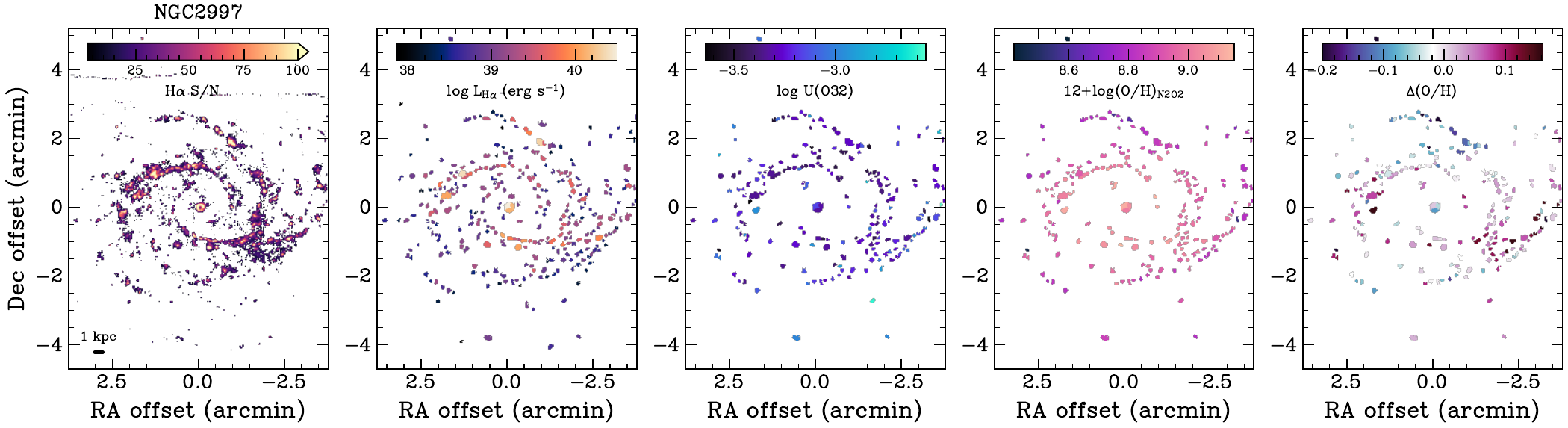}
\includegraphics[width=\textwidth]{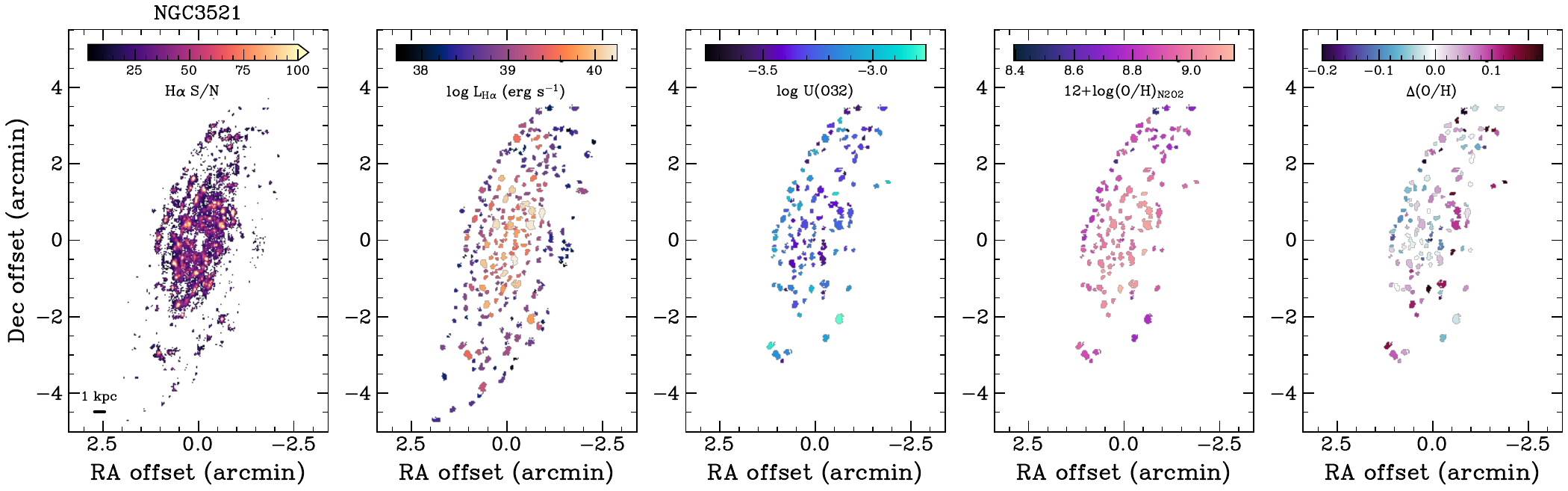}
\includegraphics[width=\textwidth]{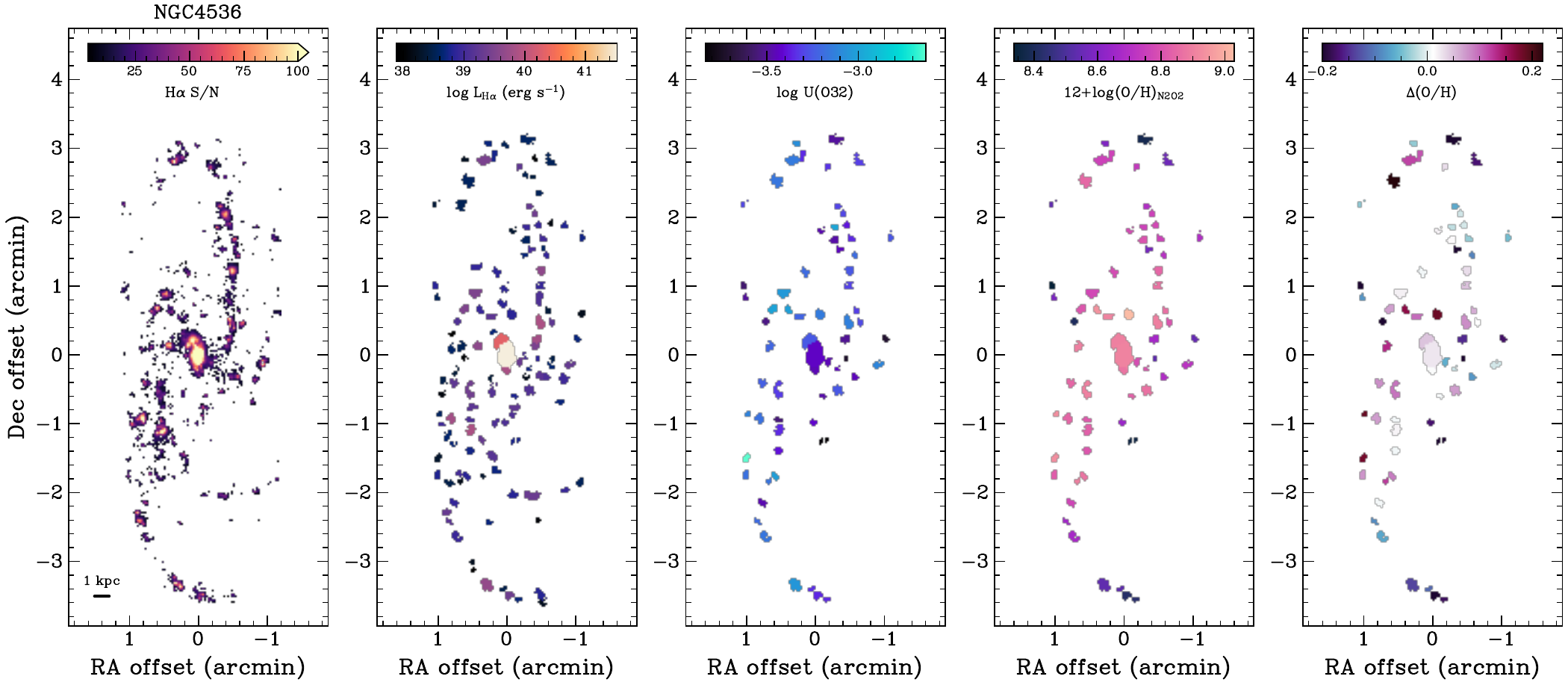}
\includegraphics[width=\textwidth]{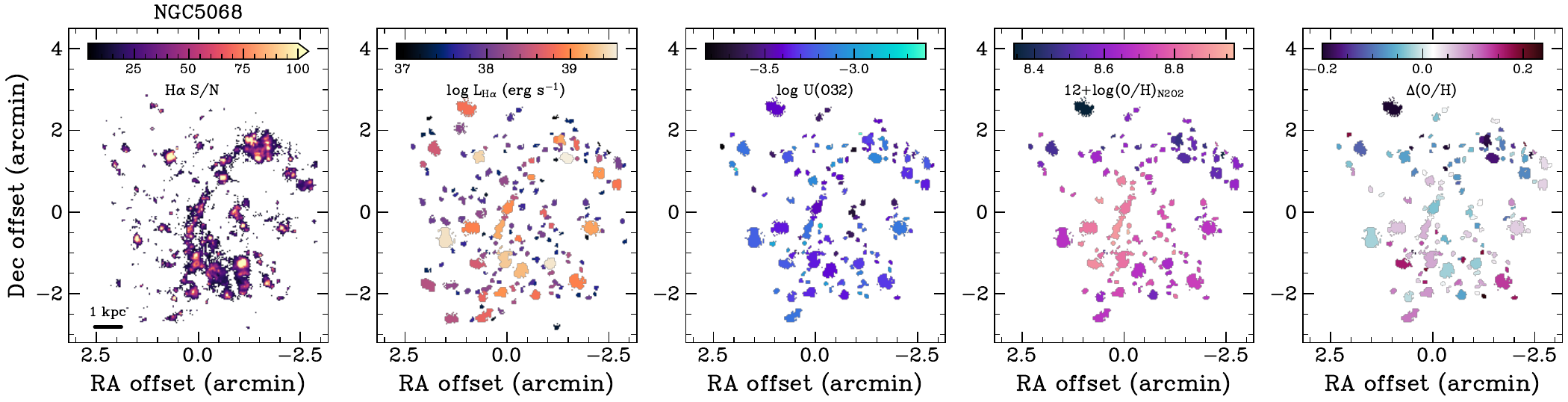}
\caption{Same as Figure~\ref{fig:galaxies}, but for NGC~2997, NGC~3521, NGC~4536, and NGC~5068.}
\label{fig:gal_gallery3}
\end{figure*}

\begin{figure*}
\includegraphics[width=\textwidth]{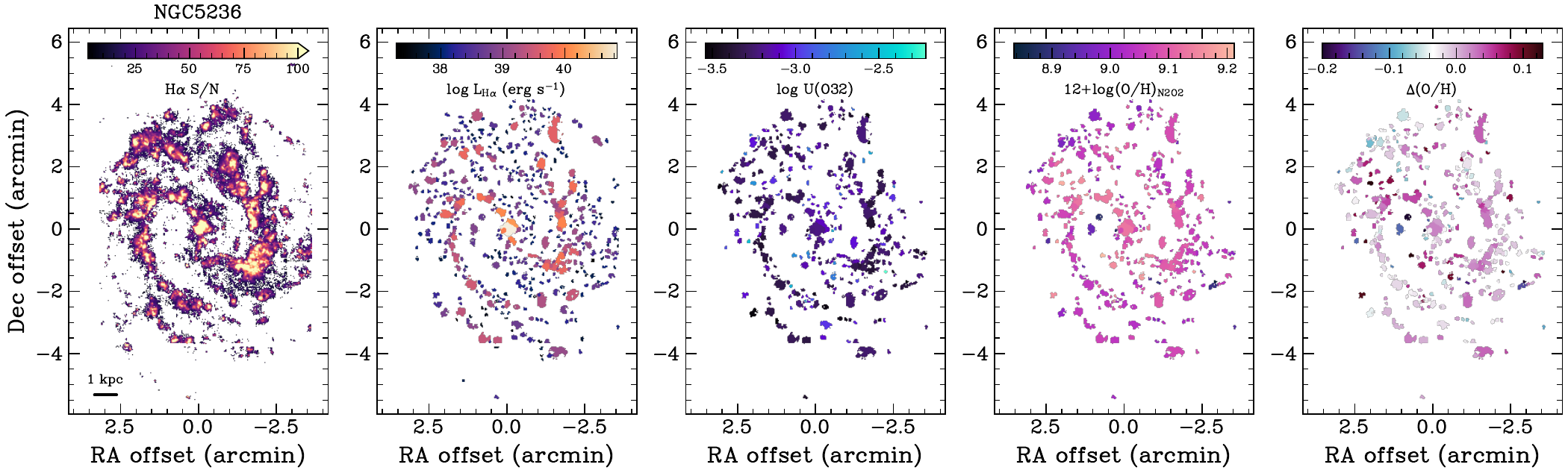}
\includegraphics[width=\textwidth]{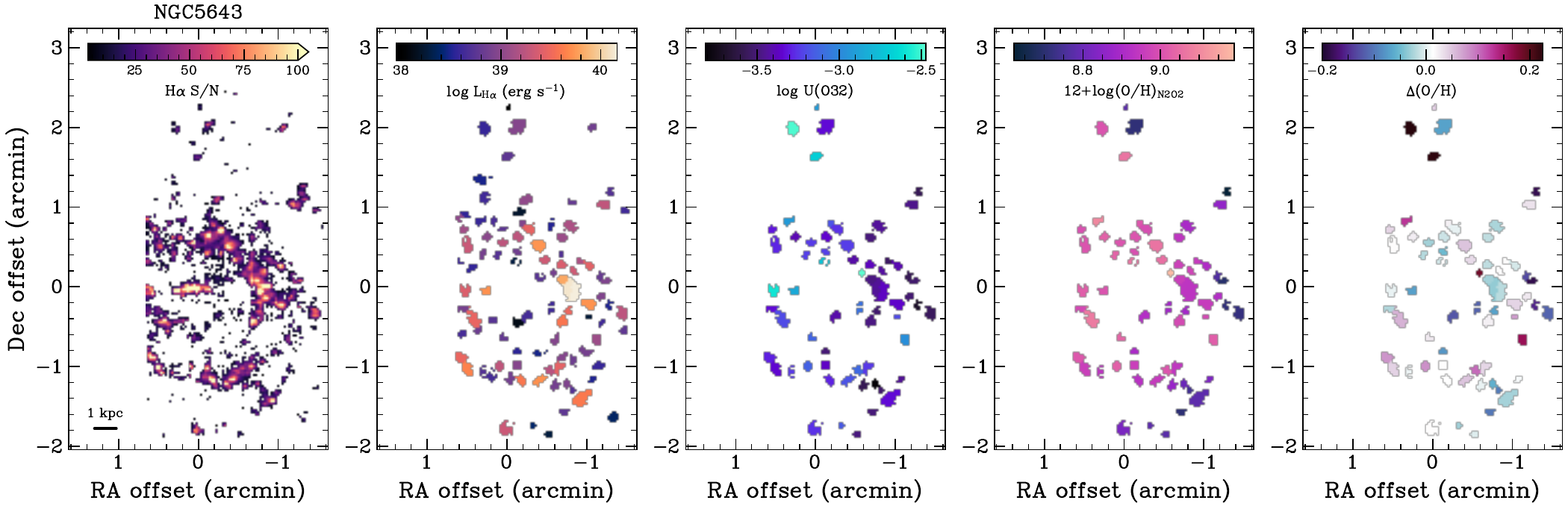}
\includegraphics[width=\textwidth]{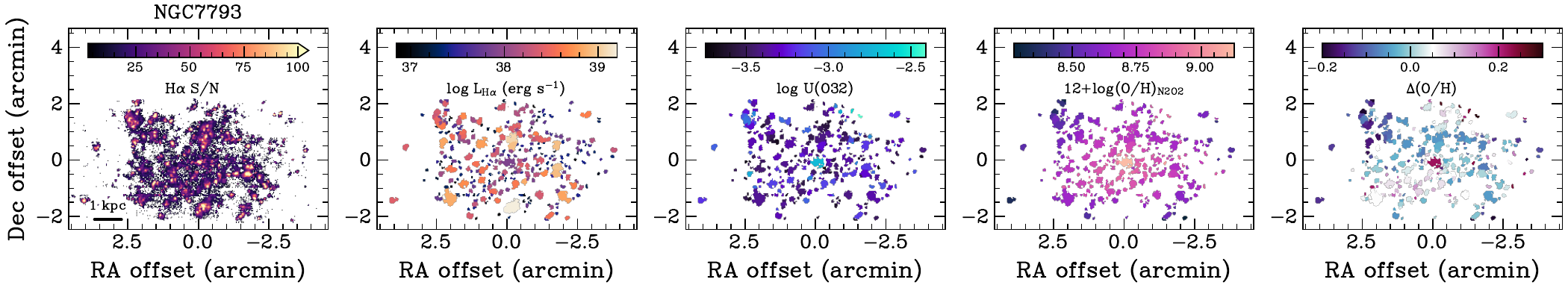}
\caption{Same as Figure~\ref{fig:galaxies}, but for NGC~5236, NGC~5643, and NGC~7793.}
\label{fig:gal_gallery4}
\end{figure*}

Figures~\ref{fig:gal_gallery}--\ref{fig:gal_gallery4} show the same view as NGC~6744 in Figure~\ref{fig:galaxies} for the remaining fifteen galaxies in the sample.

\section{Dependence on the Metallicity Calibrator}\label{sec:appendix_calibrator}
\begin{figure}
\centering
\includegraphics[width=\linewidth]{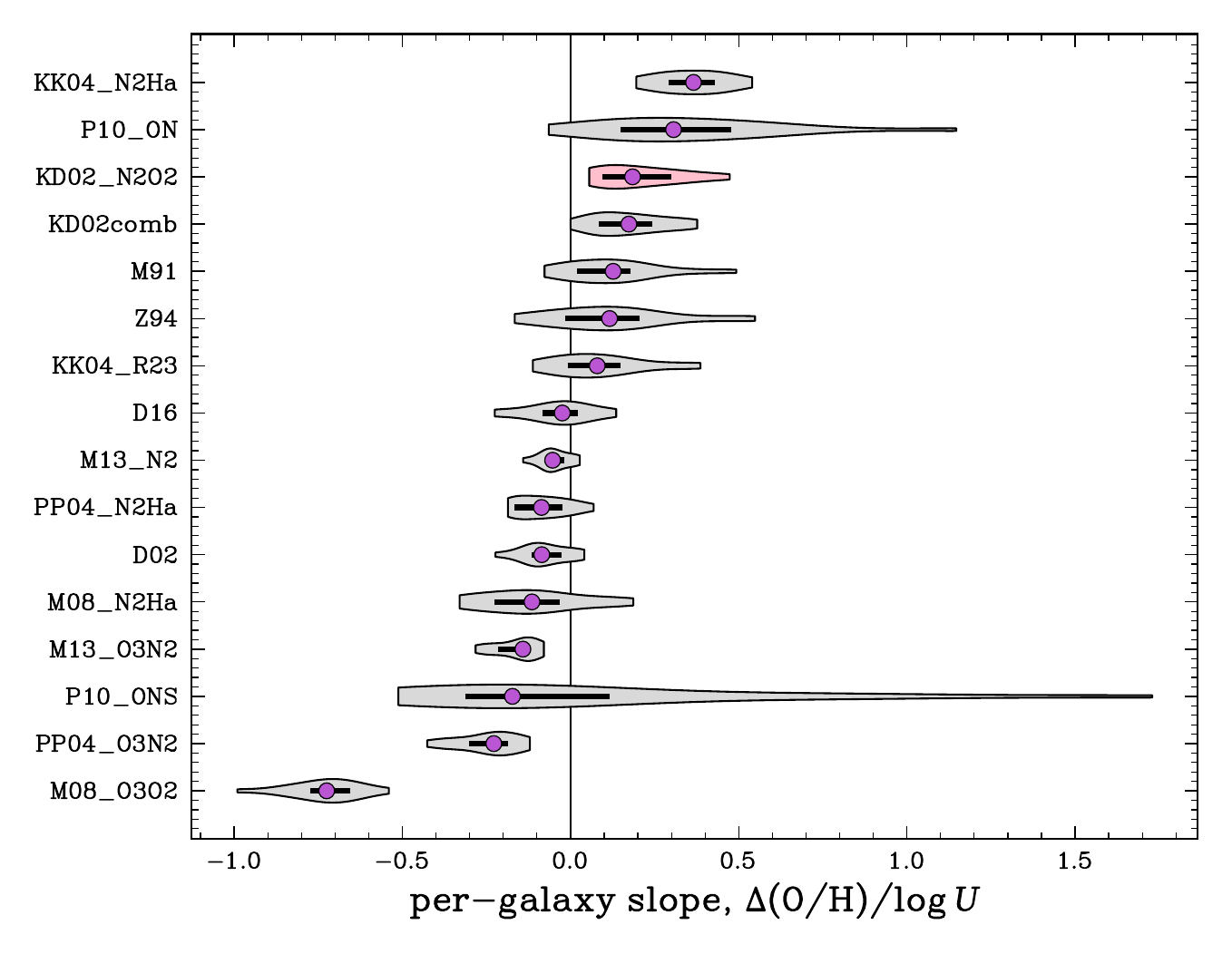}
\caption{Distribution of per-galaxy $\Delta$(O/H)--$\log U$ slopes when the \n2o2\ abundance is replaced by each strong-line calibrator in \texttt{pyMCZ} that returns finite abundances, with $\log U$ held fixed at its fiducial value (O32 with the \n2o2\ abundance), ordered by median slope. Purple points mark the median and black bars the interquartile range; \n2o2\ is highlighted. The sign of the slope follows the emission lines each calibrator shares with $\log U$: most calibrators using [O\,\textsc{ii}] give positive slopes, calibrators built only from [N\,\textsc{ii}], [S\,\textsc{ii}], and H$\alpha$ give slopes near zero, and calibrators containing [O\,\textsc{iii}] give strongly negative slopes.}
\label{fig:calibrator_slopes}
\end{figure}

To show how strongly the $\Delta$(O/H)--$\log U$ relation depends on the choice of diagnostics (Section~\ref{sec:dOH_logU}), we repeat the per-galaxy analysis replacing the \n2o2\ abundance in turn by each strong-line calibrator computed by our \texttt{pyMCZ} Monte Carlo pipeline, while holding $\log U$ and all other quantities fixed at their fiducial values. We refer to the calibrators by their \texttt{pyMCZ} names \citep{bianco16}: KD02comb is the combined method of \citet{kewley02} as updated by \citet{kewley08}, which uses \n2o2\ at high metallicity; KK04\_N2Ha is the [N\,\textsc{ii}]/H$\alpha$ calibration iterated with an O32-based ionization parameter \citep{kobulnicky04}; P10\_ONS is the ONS calibration of \citet{pilyugin10}; and M08\_O3O2, PP04\_O3N2, and M13\_O3N2 are the calibrations of \citet{maiolino08}, \citet{pettini04}, and \citet{marino13}. Figure~\ref{fig:calibrator_slopes} shows the distribution of slopes across the 16 galaxies.

The sign of the slope follows which emission lines each calibrator shares with the ionization parameter. Calibrators that use [O\,\textsc{ii}], including \n2o2\ itself (positive and significant in 14 of the 16 galaxies by slope regression, and in 13 by the Pearson test of Section~\ref{sec:dOH_logU}), KD02comb, and most of the R23- and [O\,\textsc{ii}]-based calibrations, give predominantly positive slopes, as does KK04\_N2Ha, which iterates on an O32-based ionization parameter; the exception is P10\_ONS, which also uses [S\,\textsc{ii}] and shows a wide range of slopes with a negative median. Calibrators built only from [N\,\textsc{ii}], [S\,\textsc{ii}], and H$\alpha$, which share no line with O32, give median slopes close to zero or slightly negative ($-0.12$ to $-0.02$), consistent with no physical coupling. Calibrators that contain [O\,\textsc{iii}] give strongly negative slopes, significant in all 16 galaxies for M08\_O3O2 and PP04\_O3N2 and in 14 for M13\_O3N2, because a higher [O\,\textsc{iii}] flux raises the inferred ionization parameter and lowers the inferred abundance. The relation recovered from strong lines therefore reflects the construction of the diagnostics as much as the physical conditions of the \HII\ regions.

\section{The NGC 1365 Azimuthal Null Result: A Radial-Window Sensitivity Test}\label{sec:appendix_ngc1365}

Our whole-disk test finds no significant azimuthal $\Delta$(O/H) structure in NGC~1365 (Section~\ref{sec:discussion_mixing}), whereas \citet{ho17} report a strong ($\sim0.2$~dex) signal over $0.3$--$0.7\,R_{25}$. Here we apply our test (Section~\ref{sec:azimuthal}) to their radial range and to other radial windows.

\subsection{Restricting to the Ho et al. (2017) radial range}

We note one methodological difference: \citet{ho17} test for structure in phase angle measured relative to an independently fit logarithmic spiral-arm model (excluding the inner bar-dominated region), whereas our harmonic test uses raw sky-plane azimuthal angle with no reference to any spiral-arm geometry; the comparison below is therefore a fair sensitivity check on the same underlying data and radial range, but not a strict like-for-like reproduction of their original test.

\begin{figure*}
\includegraphics[width=\textwidth]{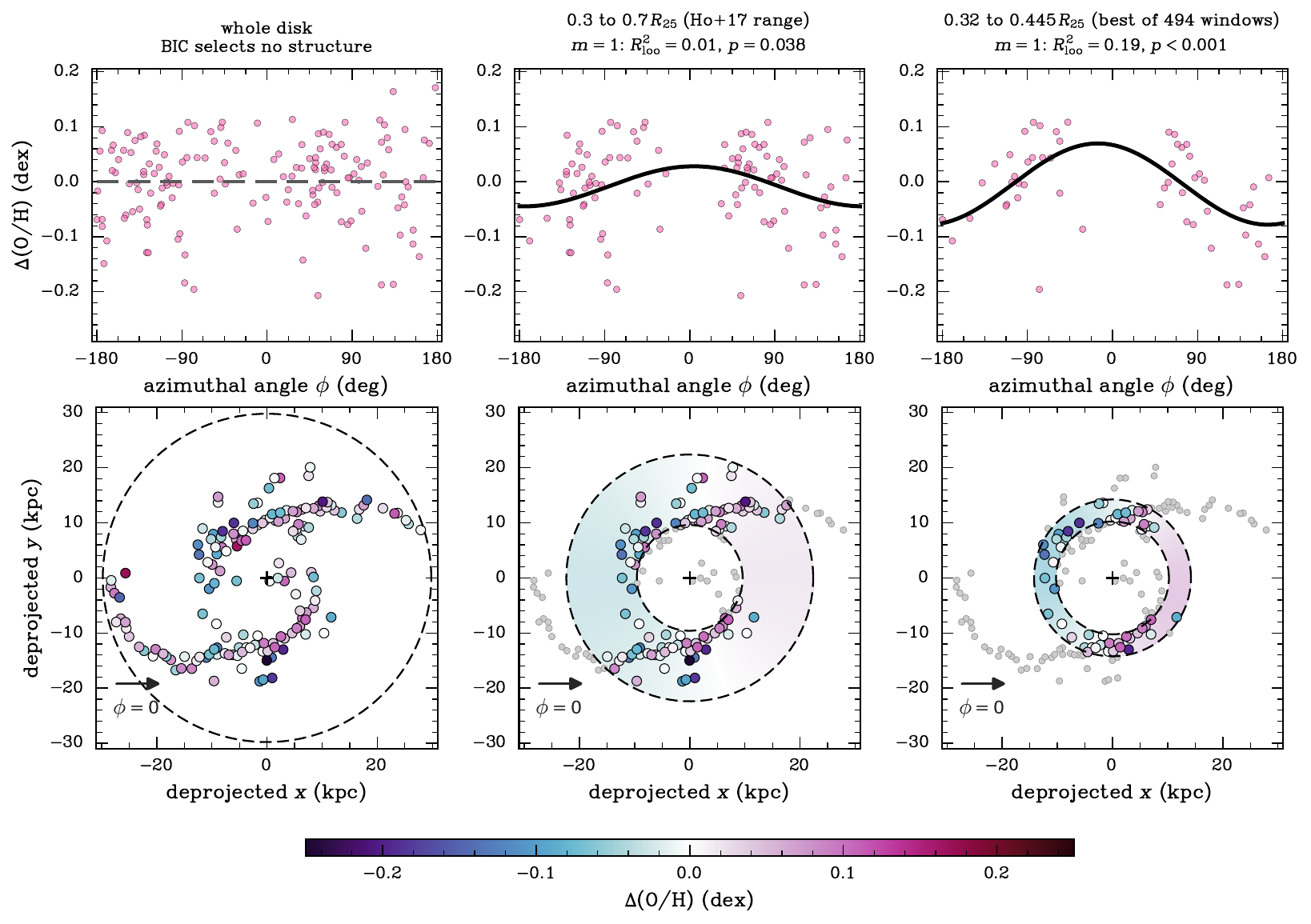}
\caption{Azimuthal $\Delta$(O/H) for NGC~1365 under three radial selections of the same catalog. \emph{Top:} $\Delta$(O/H) against azimuth for the regions in each window, with the fitted model. \emph{Bottom:} the same regions face-on; regions inside the window are colored by $\Delta$(O/H) and those outside are gray, dashed circles mark the window edges, and the model is painted inside the window as a function of $\phi$ only. The $+$ marks the galaxy center, the same in every panel, and the arrow marks $\phi=0$. \emph{Left:} the whole disk; BIC selects no structure, matching Table~\ref{tab:azimuthal_robustness}. \emph{Middle:} \citet{ho17}'s own range, with a direct $m=1$ fit; marginal and not cross-validated. \emph{Right:} the single best of 494 scanned windows (Figure~\ref{fig:ngc1365_scan}), shown only to illustrate radial-window selection, not as a detection.}
\label{fig:ngc1365_ho17_compare}
\end{figure*}

Figure~\ref{fig:ngc1365_ho17_compare} compares three treatments of the same catalog. The full disk shows no structure. Restricted to \citeauthor{ho17}'s range, an $m=1$ fit gives $R^2=0.061$ but $R^2_{\rm loo}=0.006$ ($p=0.038$), so cross-validation reduces a marginal fit to near zero. The best of 494 scanned radial windows (Section~\ref{sec:appendix_ngc1365_scan}) reaches $R^2_{\rm loo}=0.193$, but only because so many windows were tried, so it is not a detection. The galaxy center is fitted once from the full catalog and held fixed in every panel and window.

\subsection{Scanning the radial window: how much can window selection alone produce?}\label{sec:appendix_ngc1365_scan}

To test whether the whole-disk null result masks a real, localized signal, or whether comparable structure can be manufactured by trying enough radial windows, we repeated the $m=1$ fit, $R^2_{\rm loo}$, and permutation test over 494 overlapping (start, width) windows ($0.10$--$0.625\,R_{25}$ wide in steps of $0.025\,R_{25}$, start positions in steps of $0.02\,R_{25}$, minimum 25 \HII\ regions per window).

\begin{figure*}
\includegraphics[width=\textwidth]{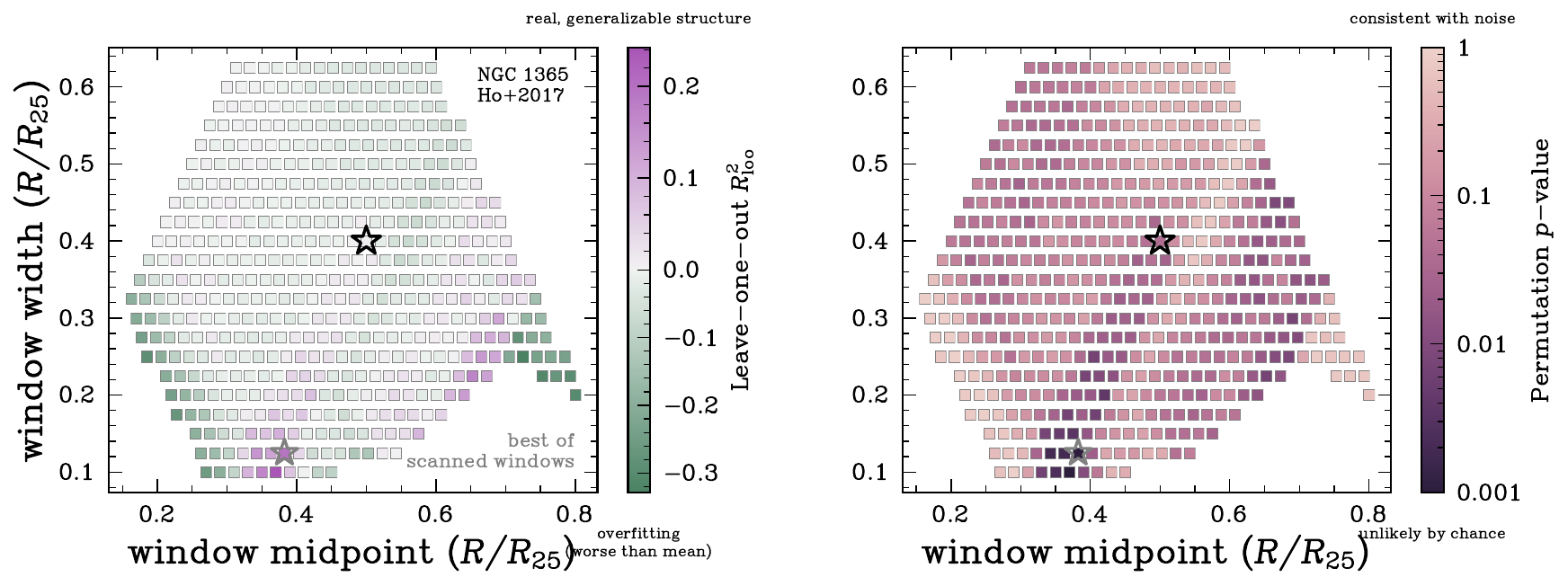}
\caption{Sensitivity of NGC~1365's azimuthal $\Delta$(O/H) signal to the radial window, scanned over 494 overlapping (start, width) combinations. \emph{Left:} leave-one-out $R^2_{\rm loo}$ on a diverging scale centered on zero; purple (positive) is genuine out-of-sample structure, green (negative) is over-fitting. \emph{Right:} the permutation $p$-value (log scale); darker is less consistent with chance. The black star marks \citet{ho17}'s range; the gray star the best-scoring window, also shown in Figure~\ref{fig:ngc1365_ho17_compare}. Its uncorrected $p=0.0005$ rises to $p\approx0.247$ once corrected for the 494 windows tried, and so is not a significant detection.}
\label{fig:ngc1365_scan}
\end{figure*}

Figure~\ref{fig:ngc1365_scan} shows the resulting $R^2_{\rm loo}$ (left) and permutation $p$-value (right) versus window midpoint and width; the black star marks \citeauthor{ho17}'s window, the gray star the best-scoring one found. The left panel uses a diverging color scale centered exactly on zero: white marks a window with no predictive power, purple marks cross-validated structure ($R^2_{\rm loo}>0$), and green marks over-fitting ($R^2_{\rm loo}<0$: the fit predicts held-out regions worse than their own mean). The right panel uses a sequential scale: dark values mean the fit beats almost all randomly shuffled trials, while light values near 1 are indistinguishable from noise.

There are two notable features that matter. First, any cross-validated structure is localized in radius. Narrow windows (width $\leq0.2\,R_{25}$) with midpoints between $0.35$ and $0.45\,R_{25}$ (11--14~kpc) mostly have $R^2_{\rm loo}>0$ (17 of 25), as do those near $0.6\,R_{25}$ (8 of 10), whereas none of the 4 narrow windows with midpoints below $0.25\,R_{25}$ do, and wide windows, including that of \citet{ho17}, average it back toward zero (only 22 of 130 windows wider than $0.45\,R_{25}$ have $R^2_{\rm loo}>0$). This is consistent with a modest, localized signal that a fit to the whole disk dilutes. The windows overlap, so these counts are descriptive and not independent tests. Second, the single best-looking window is not distinguishable beforehand from its many similarly scoring neighbors: it stands out only because 494 were tried. Multiplying its $p=0.0005$ by the number of trials (a Bonferroni correction) gives $p\approx0.247$, so we do not claim a significant detection in any one window.

Taken together, these tests show that the NGC~1365 null result depends on the radial range. A narrow window can show modest structure, but choosing the window after seeing the data is unreliable: the best of the 494 windows tried has $R^2_{\rm loo}=0.19$, yet it is not significant after a Bonferroni correction ($p\approx0.25$, a conservative estimate because the windows overlap). We therefore apply the same pre-specified, whole-disk test to every galaxy, which finds no azimuthal structure at fixed azimuth in NGC~1365. This does not rule out structure that follows its spiral arms, which is what \citet{ho17} measure.

\section{Face-on View of the Azimuthal Fits}\label{sec:appendix_faceon}

\begin{figure*}
\centering
\includegraphics[width=\textwidth]{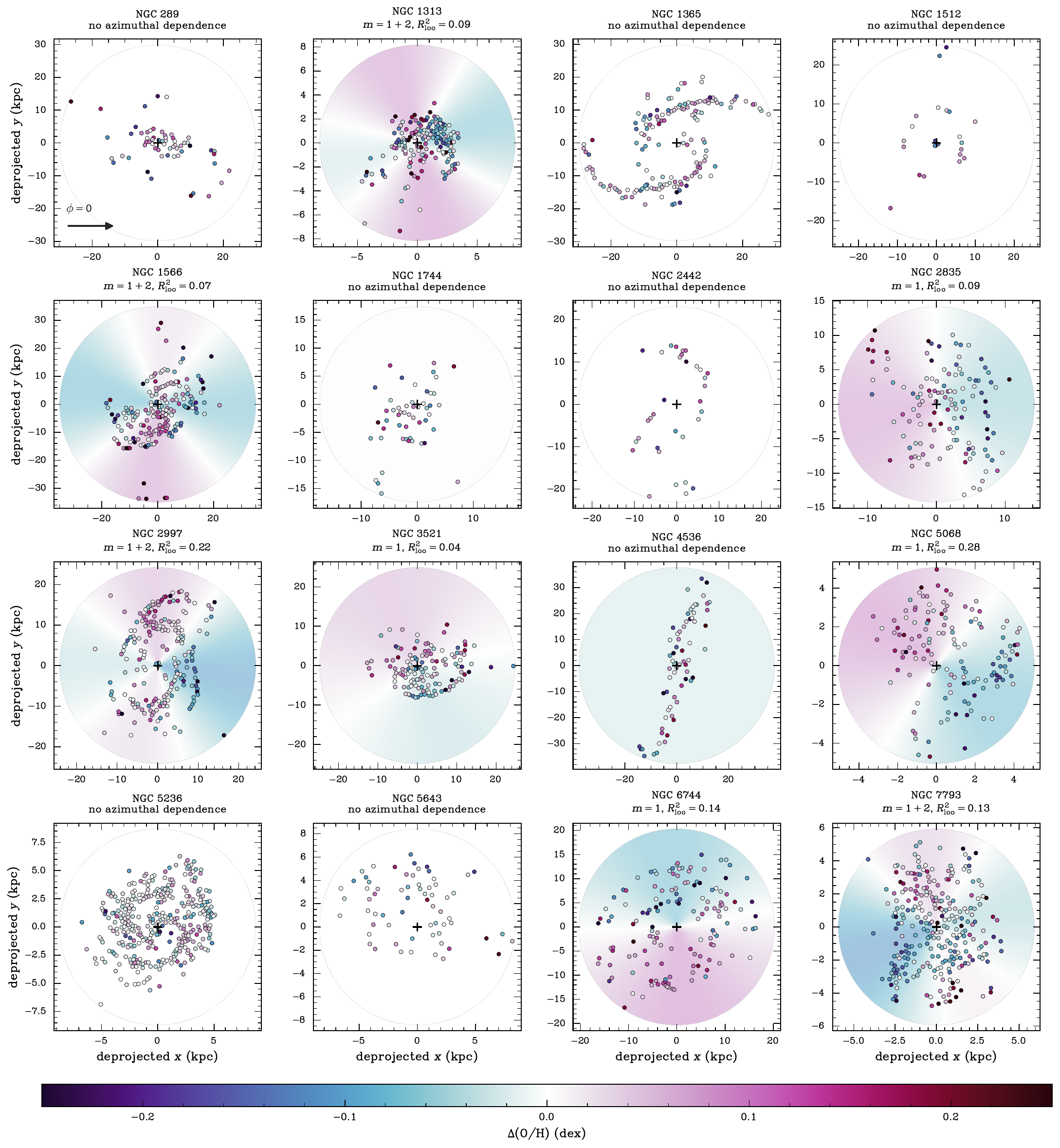}
\caption{Face-on view of the azimuthal fits for all sixteen galaxies. Each panel shows the \HII\ regions on the deprojected disk, colored by $\Delta$(O/H), over the BIC-selected model painted as a function of $\phi$ only (uniform where BIC prefers no azimuthal dependence). The $+$ marks the fitted galaxy center, and the arrow in the first panel marks $\phi=0$, the same direction in every panel. The regions are unevenly distributed in azimuth in several galaxies (for example NGC~4536), so a lack of detected structure can reflect limited coverage.}
\label{fig:azimuthal_faceon_grid}
\end{figure*}

Figure~\ref{fig:azimuthal_faceon_grid} shows the azimuthal fits of Section~\ref{sec:azimuthal} on the deprojected disk of every galaxy, as a counterpart to Figure~\ref{fig:azimuthal_dOH}.

\end{document}